\documentclass[
 amsmath,amssymb,
 aps,
 prfluid,
longbibliography,
10pt,a4paper,sort&compress,showpacs,superscriptaddress
]{revtex4-2}
\usepackage{graphicx} 
\usepackage{amsmath}
\usepackage{amssymb}
\usepackage{amsfonts}
\usepackage{bm}
\usepackage{dcolumn}

\usepackage{amsmath,amssymb,amsthm}
\usepackage{mathrsfs}
\usepackage{commath}
\usepackage{dcolumn}
\usepackage{hyperref}
\usepackage{etoolbox} 
\usepackage{siunitx}
\usepackage{multirow}

\usepackage{color}
\usepackage{xcolor}
\usepackage{overpic}

\usepackage[english]{babel}
\usepackage[caption=false]{subfig}
\addto\captionsenglish{}
\usepackage[capitalise,nameinlink]{cleveref}
\newcommand{\aref}[1]{\hyperref[#1]{Appendix}}
\usepackage{blkarray}

\begin{document}
\title{
Imbibition-driven ring formation: colloidal droplets on a permeable porous sheet
}

\author{Kenta Ishimoto}
\email{kenta.ishimoto@math.kyoto-u.ac.jp}
 \affiliation{
	Department of Mathematics, Kyoto University, Kyoto 606-8502, Japan}
 
\begin{abstract}

We numerically and theoretically investigate the fluid dynamics of a drop of colloidal suspension imbibing into a permeable porous sheet such as paper. Motivated by recent experimental reports, we study a strong imbibition regime, focusing on ring-like deposit pattern formation, which is distinct from the well-known evaporation-driven coffee ring effect. Using thin-film theory for a droplet and the two-dimensional Richards equation for the porous sheet, we consider a mathematical model, where the water flows in the droplet and in the porous sheet are mechanically coupled. 
We then find that the fluid flow only penetrates into the porous sheet from a narrow injection layer near the contact line and the associated outward flow is generated inside the droplet, transporting the colloidal particles to form a ring pattern of deposit near the contact line.
In addition to numerical simulations, we perform two matched asymptotic analyses: a boundary layer inside the contact line and a self-similar profile of saturation outside the contact line. Our asymptotic theories agree well with the full simulation results, confirming that the imbibition-driven ring formation is a robust fluid phenomenon. We also perform a table-top experiment to demonstrate the validity of the model and theory, using calligraphy ink and washi paper. Our findings provide a fluid mechanical foundation for droplet imbibition into a porous sheet, which will be useful in designing paper-based microfluidic devices.

\end{abstract}
\date{\today}

\maketitle

\section{Introduction}
\label{sec:intro}

Since the seminal works of \citet{deegan1997capillary, deegan2000contact}, ring pattern formation at the contact line of a droplet of colloidal suspension, widely known as the coffee ring effect, has attracted researchers in various fields of fluid mechanics including chemical engineering, industrial sciences, and soft matter physics. Colloidal particles within the droplet are transported by the evaporation-driven flows towards the edge of the contact line. The fluid dynamics of evaporating droplets and the associated particle transport have been theoretically and numerically developed over the past decades~\citep{gelderblom2022evaporation, wilson2023evaporation, kaplan2015evaporation, moore2025making, oliver2026asymptotic}.
The coffee ring effect has also motivated a number of industrial and engineering applications, including inkjet printing, spray coating, bioassay, and micro-patterning~\citep{soltman2008inkjet, mampallil2018review, lee2022control, li2024evaporative, yang2022application, sefiane2021patterns}. The coffee ring effect is also important in the context of drawing arts such as watercolour painting~\citep{zenit2019some, gonzalez2019pattern}, offering an interesting direction of fluid dynamics in art science. 

Ink imbibition into paper should be avoided during writing and inkjet printing. However, a permeable paper sheet is sometimes used in painting and drawing, as it offers various, unexpected patterns while the ink spreads into the sheet, as seen in 
East Asian calligraphy and ink-drawing. The coffee ring effect on a permeable porous sheet such as paper has been experimentally well studied. \citet{nilghaz2015coffee} reported a stain ring pattern at the edge of the water front in a permeable paper sheet. They also studied a droplet that contains fluorescent particles, reporting that the particles accumulate to form a ring pattern within the paper under the contact line of the droplet \citep[][Fig.~8(a)]{nilghaz2015coffee}. Since this ring pattern is distanced from the edge of the water front, they proposed different mechanisms for the accumulation near the contact line from the evaporation-driven coffee ring effect, suggesting it to be a filtering effect of the paper. 

More recently, \citet{li2020absorption} performed an experiment on a colloidal droplet imbibing into a nanoporous substrate and reported accumulations of the colloidal particles at the contact line, being separated by the liquid spreading into the porous substrate. Since the timescale of the ring formation is much faster than that of evaporation-driven flow, they argued that the particles are transported by an inner flow caused by the liquid suction in the narrow region near the contact line, proposing imbibition-driven ring formation.
\citet{venditti2021chromatographic} studied  an inkjet droplet on an uncoated commercial paper sheet and reported a similar ring formation under the contact line of the droplet, while the liquid spread out in the paper, arguing that the colloidal particles are transported by the outward imbibition-driven flow. 

\citet{zheng2024exploiting} experimentally tested droplet absorption into papers with different permeability and reported that a droplet on a porous nitrocellulose sheet formed a ring pattern at the contact line within $O(10)$ seconds, much faster than the conventional coffee ring effect. They coined this imbibition-driven ring formation the ``tunnelling coffee ring effect''.  
\citet{zou2026revealing} performed experiments on a droplet of coffee suspension on hydrophilic papers, including nitrocellulose, half-raw and whole-raw Xuan papers, and reported a similar tunnelling coffee ring effect. 
These experimental studies suggest that the imbibition-driven ring formation is a ubiquitous flow phenomenon in a droplet spreading on a two-dimensional porous substrate, although its underlying fluid mechanics has not been clarified yet.

Experiments on a droplet on a permeable substrate by \citet{pack2015colloidal}, however, showed that the fluid imbibition can suppress the flow towards the edge; hence more uniform deposition patterns are found. Motivated by this observation, \citet{pham2019imbibition} considered a thin-film formulation of a droplet on a permeable substrate with saturated perpendicular pores and numerically examined the impacts of imbibition on the inner fluid flow and particle transport, comparing with the flow driven by evaporation. Their numerical results revealed that 
even with the uniform imbibition flux profile, both evaporation
and imbibition concentrate particles towards the droplet contact line, calling for further research on droplet imbibition into porous media.  
More recently, \citet{craig2026simultaneous} considered a theoretical model for a
droplet which evaporates and imbibes into a fully flooded porous substrate that follows Darcy's law. By using the thin-film theory and large surface tension approximation, they theoretically showed that the imbibition can produce the 
outward flow in the droplet. The particles can therefore be transported by the imbibition-driven flows, although the fluid flow spreading in the dry porous sheet was not considered.

Fluid transport inside permeable porous sheets such as papers has been
recently studied both in experiments and simulations, motivated by advancements in paper-based microfluidics \citep{gong2017turning, modha2021recent, jiang2026capillary, pradela2026electrochemical}.
The flow dynamics within a porous sheet are formulated by the two-dimensional Richards equation, which was first studied in soil physics \citep{richards1931capillary}, and has been recently tested by experiments with capillary flow within papers \citep{perez2017two, wang2022spontaneous}. 

Fluid spreading dynamics in an unsaturated porous sheet were studied with the Richards equation by \citet{wang2024numerical}, where they performed a numerical simulation with uniform solute concentration as the initial condition. Their numerical results agree well with experiments on water/co-solvent imbibing into paper~\citep{wijburg2023transport}, although the model did not couple the in-paper transport with the flow inside the droplet.
More recently, \citet{hartmann2025gradient} established a modelling framework based on variational principles to incorporate the droplet and imbibition into a permeable porous substrate, focusing on a saturation hollow pattern in the porous sheet without particle transport. These papers, however, focused on the longer-time behaviour and considered both the imbibition and evaporation effects on the spreading process. Hence, the imbibition in these studies is in a relatively weak suction regime for the imbibition-driven ring formation.

The aim of this paper is therefore to provide a simple theoretical model and to resolve the fluid and particle flows for imbibition-driven ring formation. 
In doing so, we need to properly describe mechanical coupling between the fluid flows inside a droplet and those in a porous sheet. In this study, we use the thin-film theory for the droplet and the Richards equation for an unsaturated porous sheet, focusing on a permeable porous sheet such as Xuan papers and neglecting evaporation effects as the imbibition-driven ring is formed on a faster timescale. 

\begin{figure*}[!t]
\begin{center}
\begin{overpic}[width=0.9\textwidth]{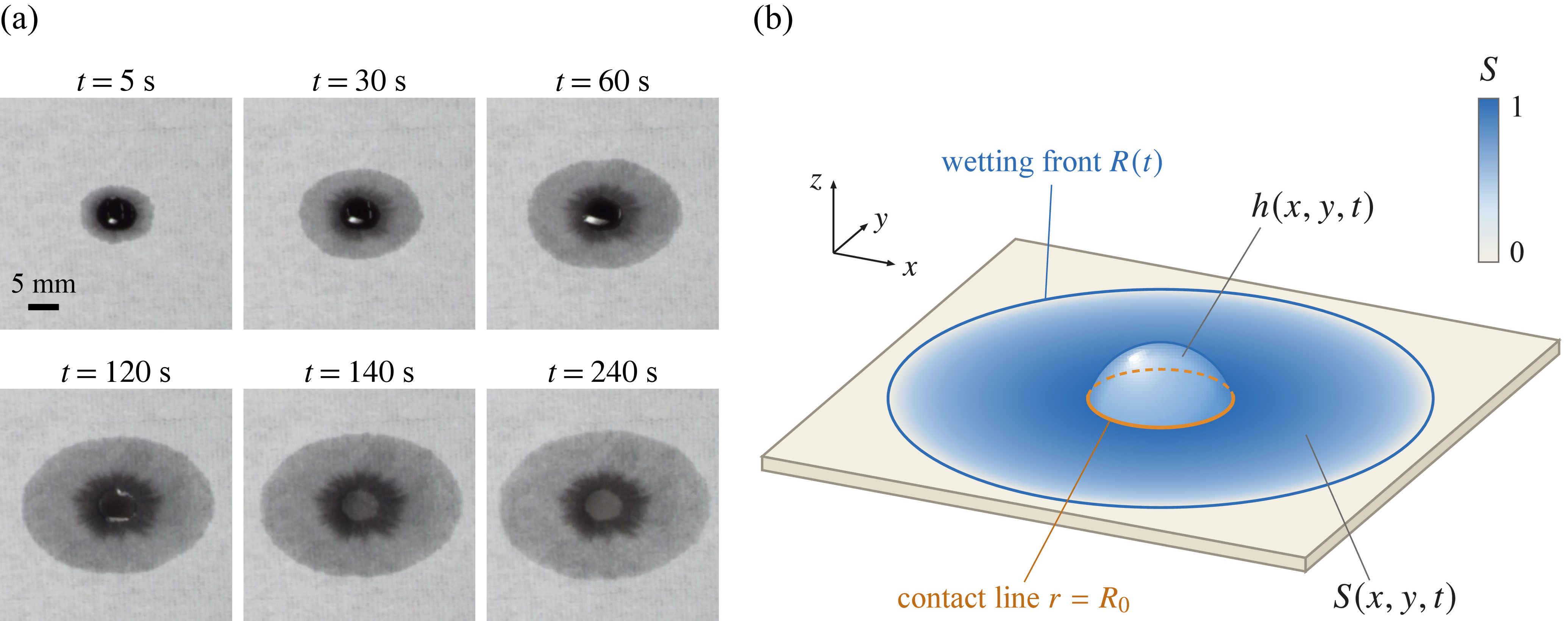}
\end{overpic}
\caption{(a) Experimental demonstration of imbibition-driven ring formation. Time sequences of ink pattern on washi paper are shown. Details of experimental setup are discussed in Section \ref{sec:expr}. (b) Schematics of the problem setting. We consider a liquid droplet on a permeable porous sheet on the $xy$ plane. The height of the droplet $h(x,y,t)$ and the saturation field $S(x,y,t)$ are the main field variables that change in time. The contact line is fixed at a circle of radius $R_0$.}
\label{fig:intro}
\end{center}
\end{figure*}

In the strong imbibition regime as in the experimental reports, our mathematical model successfully reproduces the imbibition-driven ring formation, and we find that the fluid current is injected from the narrow region near the contact line, as suggested in \citet{li2020absorption}. To further elucidate the fluid and particle transport around the narrow suction layer, we perform a matched asymptotic analysis as a guideline to interpret the simulation results for both fluid and particle transport. In the final part of this study, we also provide a table-top experimental demonstration to further validate our theoretical model. Motivated by the ring formation found in Xuan papers \citep{zheng2024exploiting, zou2026revealing}, we use a commercial calligraphy ink and washi paper. Snapshots of the emergent patterns of a dilute ink droplet are shown in Figure~\ref{fig:intro}(a).

The contents of the paper are as follows. In Section~\ref{sec:model}, we introduce our mathematical model that considers coupling between droplet dynamics and water transport in a porous sheet, together with the particle transport by the water flow. We then non-dimensionalise the model with a focus on the axisymmetric system in Section~\ref{sec:axisym}, where parameter estimates and numerical methods are also discussed. We then present the numerical and theoretical results for the water transport in Section~\ref{sec:asymp_water}, using the asymptotic theory to understand the full simulation results. Section~\ref{sec:asymp_particle} is devoted to discussing the results on particle transport and emergent deposit patterns. In Section~\ref{sec:expr}, we show a table-top experiment in Figure~\ref{fig:intro}(a) and discuss how the asymptotic theory is used to estimate the model parameters. We provide discussion and conclusions in Section~\ref{sec:disc}.

\section{Model setting}
\label{sec:model}

In this section, we present our mathematical model, which considers a liquid droplet imbibing into a thin two-dimensional permeable porous sheet such as paper. As schematically shown in Figure~\ref{fig:intro}(b), we set the paper as our $xy$ plane and the $z$ axis is taken perpendicular to the sheet.


The height of the droplet is denoted by $h(\bm{r}, t)$ with $\bm{r}=(x, y)$ and we assume that the contact line of the droplet is a circle of radius $R_0$ and is kept stationary until the droplet is completely absorbed into the sheet.
We use the thin-film approximation to describe the fluid motion inside the droplet. Suppose that the tangential flow velocity is zero at the liquid-sheet interface. The thin-film equation is then written, with fluid viscosity $\mu$ and surface tension $\gamma$, as \citep{oron1997long}
\begin{equation}
    \frac{\partial h}{\partial t}+\frac{\gamma}{3\mu}\nabla\cdot\left[h^3 \nabla (\nabla^2h)\right]=-j
    \label{eq:thin_film}
\end{equation}
where $j$ is the flux penetrating into the permeable sheet, which will be introduced later in this section. The nabla symbol $\nabla$ indicates the gradient in the $xy$ plane, i.e. $\nabla=(\partial/\partial x,\partial/\partial y)$. Gravity is neglected, as it is much smaller than the capillary suction force in this situation.


For a permeable two-dimensional substrate, we consider a thin porous medium of uniform
thickness $h_p$. To describe the water imbibition dynamics, we introduce the thickness-averaged
saturation field $S(\bm{r},t)\in[0,1]$, where $S=0$
corresponds to the moisture content in equilibrium with
the ambient environment, and $S=1$ represents complete
saturation [Figure~\ref{fig:intro}(b)].

Assuming that variations across the thickness are
negligible, the water transport within the porous sheet can be
described by the two-dimensional Richards equation
\citep{perez2017two},
\begin{equation}
 \phi h_p \frac{\partial S}{\partial t}
 =
 \nabla\cdot\left[
 \frac{h_p K_\|}{\mu}
 k_r(S)\nabla p_p
 \right]+j,
 \label{eq:Richards}
\end{equation}
where $\phi$ is the effective porosity, $K_\|$
is the in-plane permeability, $p_p$ is the liquid pressure
relative to the ambient pressure, and $k_r(S)$ is the
relative permeability. Derivation from the three-dimensional Richards equation is provided in Appendix~\ref{app:depth_ave}.
The source term $j$ represents
the water influx from the droplet per unit area.

In this study, we employ a simple power-law model as a closure for the Richards equation, 
$k_r(S)=S^m$, with $m>0$ being a model parameter. In the literature, more elaborate constitutive models, such as the Brooks-Corey model and the van Genuchten-Mualem model, have been used for paper sheets \citep{perez2017two, hartmann2025gradient}. A power-law diffusivity can also arise as the dry-limit asymptotic form of these constitutive models. We discuss these practical models further in Appendix~\ref{app:richards}, and we have confirmed that the results are qualitatively unchanged with these models. 

To describe both saturated and unsaturated regions, we adopt a simplified piecewise-linear pressure–saturation relation, similar to that employed in \citet{jiao2009airflow},
\begin{equation}
 S(p_p)=
 \begin{cases}
  0, & p_p\leq -P_\psi ~{\rm (dry)},\\
  1+p_p/P_\psi, & -P_\psi<p_p<0~{\rm (unsaturated)},\\
  1, & p_p\geq 0 ~{\rm (fully~saturated)},
 \end{cases}
 \label{eq:pressure_saturation}
\end{equation}
where $P_\psi>0$ is a characteristic capillary pressure. With this representation, the saturation remains at $S=1$ in fully saturated regions, while the liquid pressure can still vary \citep{egorov2003stability}.

In the unsaturated regime, $0<S<1$, we have
$\nabla p_p=P_\psi\nabla S$, and
Equation~\eqref{eq:Richards} becomes
\begin{equation}
 \phi h_p \frac{\partial S}{\partial t}
 =
 \phi h_p D_0 \nabla\cdot
 \left(S^m\nabla S\right)+j,
 \label{eq:Richards_PME}
\end{equation}
with $D_0=K_\| P_\psi/(\mu\phi)$.
This is a porous medium equation with a source term, and such power-law diffusivities have been widely employed
in studies of imbibition into porous media
\citep{boakye2021similarity,hayek2025simple}.

In fully saturated regions ($S=1$), in contrast, we have $\partial S/\partial t=0$ and $k_r(S)=1$, and the pressure $p_p$ remains a variable.
Equation~\eqref{eq:Richards} then reduces to
\begin{equation}
 \frac{h_p K_\|}{\mu}
 \nabla^2 p_p+j=0
 \label{eq:saturated_Darcy},
\end{equation}
which describes pressure-driven Darcy flow.


We now specify the water flux $j$ from the droplet
into the paper. Following the phenomenological
exchange framework of \citet{hartmann2025gradient},
we assume that the flux is driven by the pressure
difference between the droplet and the porous sheet.

Since we focus on the imbibition process,
we neglect reverse flow from the paper to the droplet.
The injection flux is therefore modelled as 
\begin{equation}
 j=\Lambda [p_f-p_p]_+
  H(R_0-|\bm{r}|),
 \label{eq:droplet_paper_coupling}
\end{equation}
where $[a]_+=\max(a,0)$ and $H$ is the Heaviside
step function. 
The fluid pressure in the droplet is obtained from the Young-Laplace law of the thin-film theory as $p_f=-\gamma\nabla^2 h$. A detailed derivation of Equation~\eqref{eq:droplet_paper_coupling} is provided in Appendix~\ref{app:depth_ave} in an asymptotic limit of a thin porous medium.

The corresponding transfer coefficient $\Lambda$ is  estimated
from the Darcy resistance across the paper thickness as
$\Lambda= \alpha K_\perp/(\mu h_p)$, where $K_\perp$ is
the permeability in the perpendicular direction. 
The prefactor $\alpha$ is derived by thin-paper asymptotic expansions of the three-dimensional Richards equation and provided as $\alpha=\pi^2/4$ [see Equation~\eqref{eq:current} in Appendix~\ref{app:depth_ave}].


Since we focus on a dilute suspension of colloidal particles, these particles are passively transported by an advective flow. The mass conservation equation for the particle density in the droplet, $c_d$, is written as
\begin{equation}
    \frac{\partial}{\partial t}\left(h c_d\right) + \frac{\gamma}{3\mu}\nabla\cdot \left[ c_d h^3\nabla (\nabla^2 h)\right] =\nabla\cdot(h D_d \nabla c_d) -j c_d  
    \label{eq:particle_transp_droplet},
\end{equation}
where the diffusion coefficient $D_d$ is assumed to be constant.
The particle transport in the paper sheet is similarly written as
\begin{equation}
\phi h_p\frac{\partial}{\partial t}(S c_p) - \frac{h_pK_\|}{\mu}\nabla\cdot \left[ c_p k_r(S)\nabla p_p\right] 
=\phi h_p \nabla\cdot\left[ S D_p \nabla c_p\right]+j c_d - \phi h_p\frac{\partial \sigma}{\partial t}
\label{eq:particle_transp_paper}.
\end{equation}
Here, $D_p$ is the diffusion coefficient in the porous sheet and $\sigma$ is the deposited
particle density in the sheet.
We model the particle deposit as an irreversible chemical reaction with rate constant $k_a$, yielding 
\begin{equation}
    \frac{\partial\sigma}{\partial t} = k_a\, c_p
    \label{eq:deposit}.
\end{equation}

\section{Axisymmetric system}
\label{sec:axisym}

\subsection{Non-dimensionalised axisymmetric system}

For the rest of this paper, we focus on an axisymmetric system, where the field variables $h(\bm{x},t)$ and $S(\bm{x},t)$ are reduced to the form, $h(r,t)$ and $S(r,t)$, with $r=|\bm{x}|$.
We also non-dimensionalise the model system using the initial radius of the droplet $R_0$, and the initial height of the droplet $H_0$ as the units of horizontal and perpendicular lengthscales, respectively. The characteristic timescale of the system is determined by the balance of both sides of Equation~\eqref{eq:Richards_PME} as 
$T_A = R_0^2/D_0$. The injection flux $j$ has the dimension of $H_0/T_A$ and the pressure scale is measured by the surface tension. We then take $P_\gamma:=\gamma H_0/ R_0^2$ as our characteristic pressure scale.

Writing the dimensionless variables with a hat symbol, we write below the non-dimensionalised, axisymmetric equations of the system, with $r=\hat{r}R_0$, $h=\hat{h}H_0$, $t=\hat{t}\,T_A$, $j = (H_0/T_A)\hat j$, $p_f = P_\gamma\hat{p}_f$ and $p_p = P_\gamma\hat{p}_p$.
The thin-film equation for the droplet [Equation~\eqref{eq:thin_film}] is written in the dimensionless form with the dimensionless fluid pressure inside the droplet,
\begin{equation}
    \hat{p}_f= \frac{1}{\hat{r}}\frac{\partial}{\partial \hat{r}}\left( \hat{r}\frac{\partial \hat{h}}{\partial \hat{r}}\right),
\end{equation}
as
\begin{equation}
    \frac{\partial\hat{h}}{\partial \hat{t}} = -\frac{\mathcal T}{3\hat{r}}\frac{\partial }{\partial \hat{r}}\left[\hat{r} \hat{h}^3\frac{\partial \hat{p}_f}{\partial \hat{r}} \right] - \hat j
    \label{eq:NondimW1},
\end{equation}
where $\mathcal{T}$ is the dimensionless number that represents the ratio of the timescale of paper spreading to the timescale of capillary relaxation $t_{\rm cap}$, given by
\begin{equation}
\mathcal{T} = \frac{T_A}{t_{\rm cap}} = \frac{\gamma H_0^3}{\mu D_0 R_0^2},~~ t_{\rm cap} = \frac{\mu R_0^4}{\gamma H_0^3}.
\end{equation}
To further interpret this dimensionless number $\mathcal{T}$, we consider the capillary number, $Ca = \mu U/\gamma$ with characteristic flow speed $U=D_0/R_0$, and introduce a scaled capillary number as $\overline{Ca}:=Ca(R_0/H_0)^3$, leading to
$\mathcal{T}=1/\overline{Ca}$ \citep{oron1997long}. \citet{craig2026simultaneous} also introduces this scaled capillary number and assumes it is sufficiently small.

The Richards equation for the water transport [Equation~\eqref{eq:Richards}] is then written in the axisymmetric dimensionless form as 
\begin{equation}
  \frac{\partial S}{\partial \hat{t}} = \frac{1}{\Psi}\frac{1}{\hat{r}}\frac{\partial}{\partial \hat{r}}\left[ \hat{r}S^m\frac{\partial\hat{p}_p}{\partial\hat{r}}\right] + G\hat j
  \label{eq:NondimW2},
\end{equation}
where 
\begin{equation}
    S(\hat{p}_p) = \begin{cases}
        0, & \hat{p}_p\leq -\Psi~{\rm (dry)}\\
        1+\hat{p}_p/\Psi, & -\Psi< \hat{p}_p <0~{\rm (unsaturated)}\\
        1, &\hat{p}_p\geq0~{\rm (fully~saturated)}
    \end{cases}, 
\end{equation}
and we have introduced dimensionless numbers,
\begin{equation}
    \Psi = \frac{P_\psi}{P_\gamma}~,~~G = \frac{H_0}{\phi h_p}.
\end{equation}
Here, $\Psi$ represents the ratio between capillary force and the surface tension, and $G$ characterises the drop-to-paper capacity ratio.

The dimensionless form of the injection flux is then provided as
\begin{equation}
    \hat{j} = \mathcal K\,[\hat{p}_f - \hat{p}_p]_+\,H(1-\hat{r})
    \label{eq:NondimW3},
\end{equation}
where $\mathcal{K}$ is the dimensionless number representing imbibition conductance, given by
\begin{equation}
    \mathcal{K} = \frac{\Lambda P_\gamma T_A}{H_0}=\frac{\alpha K_\perp P_\gamma T_A}{\mu h_p H_0}.
\end{equation}
For later use, we introduce an alternative dimensionless number calculated from $\Psi$, $G$ and $\mathcal{K}$, 
\begin{equation}
    \varepsilon := (\Psi\,G\,\mathcal K)^{-1/2} = \frac{h_p}{\sqrt{\alpha} R_0}\sqrt{\frac{K_\|}{K_\perp}}.
\end{equation}
To physically interpret $\varepsilon$, we consider the pressure-driven Darcy flow in the saturated region [Equation~\eqref{eq:saturated_Darcy}], which has the dimensional form,
\begin{equation}
    \ell_{\rm inj}^2\nabla^2p_p-p_p=-p_f
    \label{eq:ell_inj},
\end{equation}
with $\ell_{\rm inj}=h_p(K_\|/\alpha K_\perp)^{1/2}$. 
Here, $\ell_{\rm inj}$ indicates the injection decay length, which is the characteristic lengthscale for the pressure $p_p$ relaxing to $p_f$. 
Since $\varepsilon=\ell_{\rm inj}/R_0$, the dimensionless number $\varepsilon$ is physically interpreted as the dimensionless injection decay length.

To non-dimensionalise the particle transport equations, we use 
$\hat{D}_d = D_d T_A/R_0^2$,
$\hat{D}_p= D_p T_A/R_0^2$, and 
$\hat{k}_a = k_a T_A$ and rewrite Equations~\eqref{eq:particle_transp_droplet}-\eqref{eq:particle_transp_paper} in the axisymmetric form as
\begin{align}
    \frac{\partial (\hat{h} \hat{c}_d)}{\partial \hat{t}} + \frac{\mathcal T}{3}\,\frac{1}{\hat{r}}\frac{\partial}{\partial \hat{r}}\left[\hat{r}\hat{h}^3\,\hat{c}_d\,\frac{\partial\hat{p}_f}{\partial \hat{r}}\!\right] 
    &=  \frac{\hat{D}_d}{\hat{r}}\frac{\partial}{\partial \hat{r}}\left(\hat{r}\hat{h}\frac{\partial \hat{c}_d}{\partial \hat{r}}\right)-\hat{j} \hat{c}_d, \label{eq:NondimP1}  \\
    \frac{\partial (S \hat{c}_p)}{\partial \hat{t}} - \frac{1}{\Psi\hat{r}}\frac{\partial}{\partial \hat{r}}\left(\hat{r} S^m\,\frac{\partial \hat{p}_p}{\partial \hat{r}}\hat{c}_p\right) 
    &= \frac{\hat{D}_p}{\hat{r}}\frac{\partial}{\partial \hat{r}}\left(\hat{r}\,S\,\frac{\partial \hat{c}_p}{\partial \hat{r}}\right)+G\hat{j}\hat{c}_d - \hat{k}_a\hat{c}_p
    \label{eq:NondimP2}.
\end{align}

Our model therefore consists of the equations for the water transport [Equations~\eqref{eq:NondimW1},\eqref{eq:NondimW2} and \eqref{eq:NondimW3}] and for particle transport [Equations~\eqref{eq:NondimP1}-\eqref{eq:NondimP2}]. For the rest of this paper, we drop the hat symbol for dimensionless parameters and variables for brevity. 

Since the system contains multiple physical parameters, we first survey possible ranges of these model parameters with a focus on ink droplet imbibition into a sheet of permeable paper.

\begin{table*}
\caption{Estimated parameter values for the physical system and base parameter set used in the numerical simulation. Evaluations of these values are mainly made for paper sheets and explained in the main text. The base value is chosen to follow the experimental data in Section \ref{sec:expr}. The symbol $^\ast$ indicates that the value is estimated from the experimental demonstration, and parameters with no symbols are our choice. 
The symbol $^{\ast\ast}$ indicates the parameters derived from the measured values and our chosen values.}
\label{tab:params}
\begin{ruledtabular}
\begin{tabular}{clcccc}
Parameter & Meaning & Range & Base Value \\
\hline
\multicolumn{3}{l}{\textbf{Dimensional quantities}} \\
$V$  & Droplet volume ($\mu$L) & 1--20 &  20$^\ast$  \\
$R_0$ & Contact-line radius (mm) & 1--5 &  3.4$^\ast $ \\
$h_p$ & Paper thickness ($\mu$m) & 40--200 &  83$^{\ast\ast} $ \\
$\phi$ & Porosity & 0.5--0.8 &   0.7  \\
$D_0$ & Capillary diffusivity (m$^2$/s) & 
$10^{-6}-10^{-5}$&  $1.6\times10^{-6}$$^\ast$  \\
$P_\psi$ & Paper capillary pressure (kPa) & 2--30 &  3.6$^{\ast\ast}$\\
$K_\|/K_\perp$ & Permeability anisotropy & 1.5--20 &   10$^{\ast\ast}$  \\
\hline
\multicolumn{4}{l}{\textbf{Dimensionless numbers}} \\
$G$ & Drop-to-paper capacity ratio & 1.5--71  & 19$^\ast$ \\
$\varepsilon$ & Dimensionless injection decay length  & 0.006--0.4 & 0.05  \\
$\mathcal{T}$ & Inverse of scaled capillary number & 24--20000  &5200$^{\ast\ast}$  \\
$\mathcal{K}$ & Dimensionless imbibition conductance & $10^{-3}$--1.2  & 0.04\\
$\Psi$ & Dimensionless sheet saturation pressure  & 100-20000  & 530$^{\ast\ast}$ \\
$m$ & Power-law exponent & 0.7--8  &  3 \\
$\hat{k}_a$ & Deposition rate & - &  0.3\\
\end{tabular}
\end{ruledtabular}
\end{table*}

\subsection{Parameter estimates}

We now discuss estimates of the parameter values of the system, which contain three dimensionless numbers, $\Psi$, $G$ and $\mathcal{K}$, for water dynamics and three additional parameters, $\hat{D}_d$, $\hat{D}_p$ and $\hat{k}_a$, for particle dynamics. The Richards equation contains a model parameter, $m$, which should also be specified in the calculations.

The droplet volume reported in experiments of imbibition into porous media typically ranges from 1 to 10~$\mu$L
\citep{venditti2021chromatographic, zheng2024exploiting,
karimnejad2024pore, trosseille2026coupled, zou2026revealing, karimnejad2027transport}, 
while the droplet size can be taken arbitrarily in experiments. In our experimental demonstration shown in Figure~\ref{fig:intro}(a), we used 10-20 $\mu$L of dilute ink suspension. The contact angle is reported to decrease over time from approximately 27 degrees \citep{li2020absorption, trosseille2026coupled}.

The typical thickness of the paper is known to be about $100$~$\mu$m \citep{alava2006physics} and measurements report
105-150 $\mu$m for
uncoated industrial paper 
\citep{aslannejad2017study}, and 203~$\mu$m for filter paper
\citep{patari2020liquid}. Other reports suggest a typical range of thickness, 40-110~$\mu$m for Japanese washi papers
\citep{shin2023multivariate}, 100-150 $\mu$m for Korean Hanji \citep{han2021characterization} and 67-89 $\mu$m for Chinese Xuan papers \citep{chen2003traditional}.
The paper porosity is measured as 0.5 for uncoated industrial paper \citep{aslannejad2017study}, 0.66-0.80 for Xuan paper \citep{shao2019new}, and 0.78 for filter paper
\citep{patari2020liquid}.

From comparisons with other simulation studies  \citep{perez2017two, aslannejad2017study, rath2018experimental, murali2020infrared, gerlero2023open, mehta2025based}, we estimate the power-law exponent $m$ as $m=0.7-8$ by comparing the different models at the asymptotes at the saturation front [see  Appendix~\ref{app:richards} for details]. In the simulations, we use $m=3$ as the base case and explore $m$ in the range, $2\leq m \leq 6$ [see also Appendix~\ref{app:richards}].
Capillary diffusivity, $D_0$, and paper saturation pressure, $P_\psi$ may also be estimated from the other constitutive law used in these simulation studies, providing a range of $D_0=10^{-6}-10^{-5}$~m$^2/$s and $P_\psi=2-30$~kPa.

The anisotropy ratio of permeability, $K_\|/K_\perp$ may differ between materials and preparation, ranging 1.5-20 \citep{lindsay1993a}. We use the surface tension $\gamma=0.072$ N/m for the air-water interface and fluid viscosity $\mu=10^{-3}$ Pa\,s.

The physical and model parameters are summarised in Table~\ref{tab:params}, where we also show the base parameter set for the numerical simulations in this study. Some of these values are obtained from the experimental demonstration in Figure~\ref{fig:intro}(a) and details are discussed in Section~\ref{sec:expr}.

As seen in Table~\ref{tab:params}, 
key dimensionless parameters for water dynamics are in an asymptotic regime with
\begin{equation}
\varepsilon, G^{-1}, \mathcal{T}^{-1}, \Psi^{-1}\ll 1
\label{eq:asym_regime}.
\end{equation}
In particular, $\varepsilon\ll 1$ indicates the narrow injection layer, in which the water imbibes into the porous sheet. 

Diffusion coefficients in the particle convection-diffusion dynamics are typically very small. For a particle of radius $100$~nm, a typical size of colloidal particles in coffee grains and ink particles, the Einstein relation provides $\hat{D}_d\approx 1\times 10^{-6}$ and the diffusion coefficient in a porous sheet is even smaller. We set $\hat{D}_d = \hat{D}_p = 10^{-3}$ as a regularisation parameter of the convection-diffusion equations, which is further discussed in the next section. We confirmed that the choice of these values of diffusion coefficients does not affect the result. Values for the deposition rate $\hat{k}_a$ are not experimentally available and may strongly depend on the material's finer structure and affinity between the suspended particles and the porous medium. We therefore take three different values $\hat{k}_a=0.1, 0.3, 0.5$ in our simulation. 

In the following two sections, we discuss the water transport [Section~\ref{sec:asymp_water}] and the particle transport driven by the flow [Section~\ref{sec:asymp_particle}], with a particular focus on the asymptotic regime in Equation~\eqref{eq:asym_regime}.

\subsection{Numerical methods}

We numerically solve the axisymmetric system by a cell-centred finite-volume
method on a uniform grid with $\Delta r = R_0/200$, on the paper domain
$0 < r < R_\infty = 6R_0$. The computational domain $R_\infty$ is taken sufficiently large and the initial droplet is set as a parabolic cap $h = H_0(1 - r^2/R_0^2)$, which is the equilibrium shape of the thin-film model. The paper is initially set almost dry,
$S = S_i = 10^{-3}$ to regularise the computation.

We use the backward (implicit) Euler method for time marching, with the film
mobility $h^3/3$ evaluated at the previous time step so that the film equation
is linear in the new film height. 
The time step is adapted to the number of iterations, with
$\Delta t \le 10^{-3}\,T_A$.
The Richards equation is discretised in a mixed form, keeping the time derivative term as
$S(p_p^{n+1}) - S(p_p^n)$ with $n$ being the index of the time iteration, and the resulting nonlinear system is solved by the
modified Picard iteration \citep{celia1990general}.
The film and the paper are coupled by a Picard iteration on the exchange
flux $j$, which is treated implicitly in both equations. After convergence, the
film is solved once more with the converged $j$, so that the film and the
paper exchange exactly the same flux. For numerical regularisation at a small droplet height $h$, we multiply the flux $j$ by a regularisation factor, $\chi_h$, given by $\chi_h =h^2/(
h^2 +\varepsilon_h^2)$ with $\varepsilon_h=10^{-3}$.

The particles are transported passively by the water flow, with diffusion and
adsorption, and their transport equations are solved by a fully implicit first-order upwind scheme. The
discrete water fluxes and the injection flux $j$ of the accepted water step are
used, which ensures the discrete conservation of particles. The particle diffusivities are set to small regularising values $\hat{D}_d = \hat{D}_p = 10^{-3}$, comparable to the numerical diffusion of the upwind scheme. We confirmed that the deposit profiles were insensitive to grid refinement, indicating that the particle transport is controlled by advection and adsorption rather than by diffusion.

When the droplet volume becomes smaller than $0.1\%$ of its initial value, we remove
the fluid and particles inside the droplet and we denote this time by $t_d$. For
$t \ge t_d$, we solve only the dynamics in the paper with $j = 0$. 

For $t < t_d$, the droplet volume $V_d$ and the water volume in the porous sheet $V_p$
satisfy
\begin{align}
  \frac{d}{dt}\left(V_d + V_p\right)
  = 2\pi\frac{d}{dt}\int_0^{1} r h\,dr
  + \frac{2\pi}{G}\frac{d}{dt}\int_0^{R_\infty} r S\,dr = 0,
\end{align}
which follows from Equations~\eqref{eq:NondimW1} and~\eqref{eq:NondimW2}.
Similarly, the particle mass in the droplet $M_d$, the undeposited particles in
the paper $M_p$, and the deposited particles $M_\sigma$ satisfy
\begin{equation}
  \frac{d}{dt}\left(M_d + M_p + M_\sigma\right)
  = 2\pi\frac{d}{dt}\int_0^{1} r h c_d\,dr
  + \frac{2\pi}{G}\frac{d}{dt}\int_0^{R_\infty} r\left(S c_p + \sigma\right)dr = 0.
\end{equation}
In the base-case computation, the relative error in the total water volume was below
$2\times 10^{-6}$, and that in the total particle mass was below $10^{-13}$.

\section{Fluid dynamics of water imbibition into a porous sheet}
\label{sec:asymp_water}

In this section, we consider the water dynamics in the asymptotic regime of Equation~\eqref{eq:asym_regime}. We first present the simulation results for the base parameter set and then provide the asymptotic theory to elucidate the mechanisms behind the numerical results.

\begin{figure*}[!t]
\begin{center}
\begin{overpic}[width=0.95\textwidth]{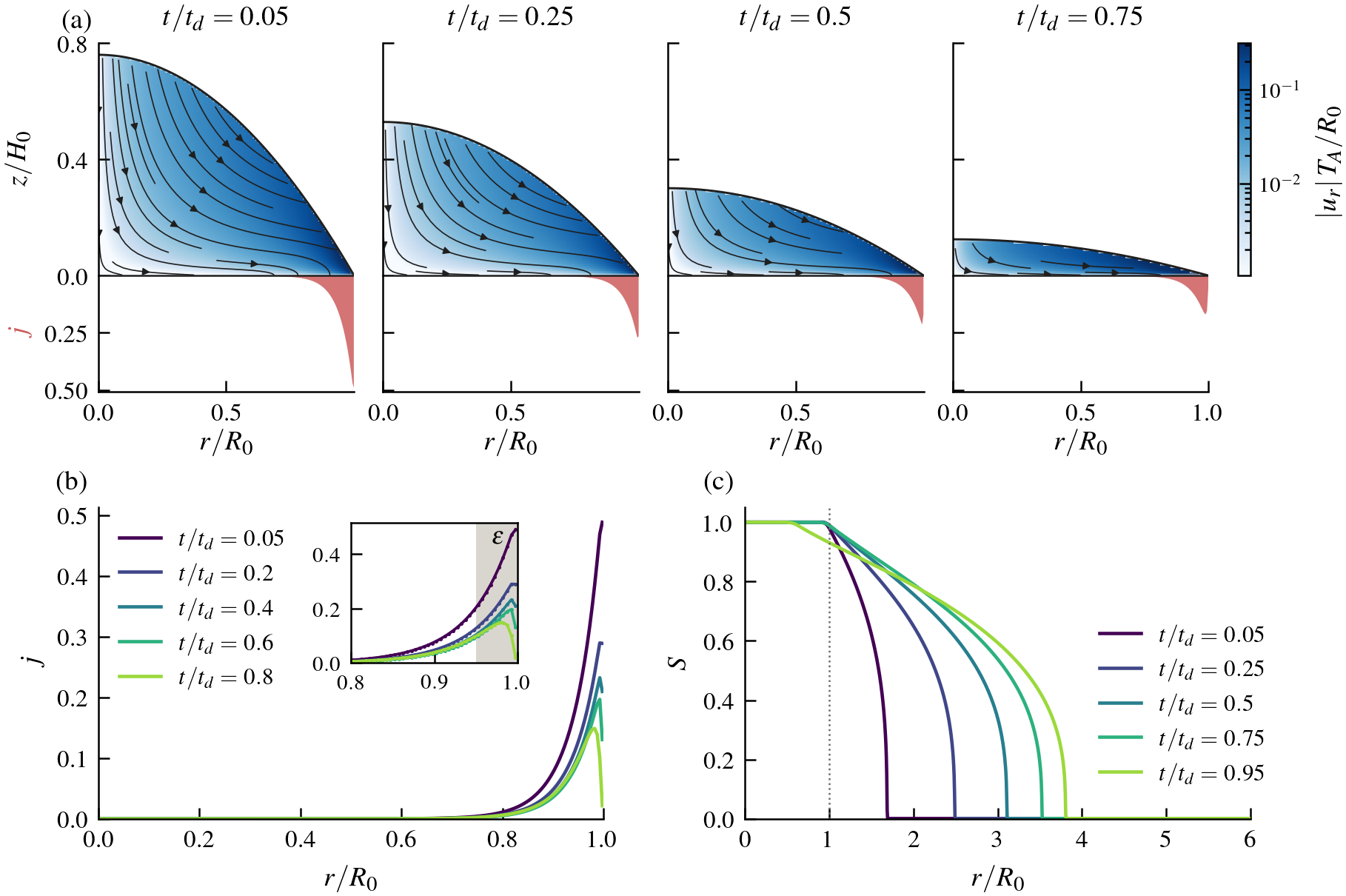}
\end{overpic}
\caption{Numerical results of water flow dynamics of a droplet imbibing into a porous sheet with the base parameter set in Table~\ref{tab:params}. (a) Time evolution of the flow field in a droplet with horizontal fluid speed shown in colour. The injection current $j$ is also shown in red. (b) Time sequences of imbibing flux with enlarged plots near the contact line in the inset. The shaded band corresponds to the injection region of $\varepsilon=0.05$.  (c) Time sequences of the saturation field.}
\label{fig:fig_overview}
\end{center}
\end{figure*}

\subsection{Numerical results}

As a representative case, we show in Figure~\ref{fig:fig_overview} the numerical results on the axisymmetric droplet-water system with the base parameter set in Table~\ref{tab:params}. In this simulation, the droplet disappearance time was $t_d=15.99$.

Immediately after the droplet is placed on a dry porous sheet, the sheet under the droplet becomes fully saturated and the water starts to spread out in the sheet. Inside the droplet, the outward fluid flow is generated as shown in Figure~\ref{fig:fig_overview}(a), where the arrows indicate the streamlines and colour depicts the horizontal fluid speed. The strongest flux is found near the contact line ($R=1$), and the 
water injection into a porous sheet, $j(r,t)$, occurs almost only in this narrow region [Figure~\ref{fig:fig_overview}(a,b)]. The water front then evolves with a decreasing spreading speed over time, as seen in the plots of the saturation field $S(r,t)$ of Figure~\ref{fig:fig_overview}(c). 

The outward flow current inside the droplet is therefore expected to transport particles and the strong injection in the narrow region near the contact line could form a ring deposition pattern. In this section, however, we first investigate the water transport in detail, before moving to the particle transport. 
The imbibition-driven outward flow is robustly observed in a wide range of parameter values for the asymptotic relations in Equation~\eqref{eq:asym_regime}. Below, we use asymptotic analysis to discuss how this flow field is generated.

\subsection{Droplet shape and initial water supply}

We start with the droplet shape dynamics. From Equation~\eqref{eq:NondimW1} and strong surface tension with $\mathcal{T}^{-1}\ll 1$, the droplet height is quasi-steady, i.e.,
\begin{equation}
    \frac{1}{r}\frac{\partial}{\partial r}\left( rh^3\frac{\partial p_f}{\partial r}\right)=0.
\end{equation}
The constant $rh^3 \partial p_f/\partial r$ is found to be zero, by analysing the value at $r=0$. Hence, $p_f={\rm const}$. Remembering $p_f=-r^{-1}\partial/\partial r[r (\partial h/\partial r)]$, we have
\begin{equation}
    h(r,t)=A(t)(1-r^2)+O(\mathcal{T}^{-1}),~~p_f(t)=4A(t)+O(\mathcal{T}^{-1}),
    \label{eq:asym_droplet}
\end{equation}
where $A(t)$ is an unknown function with $A(0)=1$. 

In the initial period, the porous sheet beneath the droplet is unsaturated and $p_p=\Psi(S-1)$. By plugging this  into Equation~\eqref{eq:NondimW2}, the saturation field inside the contact line ($0\leq r\leq 1$) satisfies
\begin{equation}
    \frac{\partial S}{\partial t}=\frac{1}{r}\frac{\partial}{\partial r}\left(rS^m \frac{\partial S}{\partial r}\right)+G\mathcal{K}[p_f+\Psi(1-S)]
    \label{eq:asym_init}.
\end{equation}
With $p_f=O(1)$ from Equation~\eqref{eq:asym_droplet} and  $G\mathcal{K}\Psi=1/\varepsilon^2$, by taking the dominant term  in Equation~\eqref{eq:asym_init}, we have
$\partial S/\partial t\sim \varepsilon^{-2}(1-S)$,
which indicates that the paper under the droplet saturates on the timescale of $t=O(\varepsilon^2)$.

We then introduce a rescaled time variable to further resolve the initial water supply, as $\tilde{t}=t/\varepsilon^2$.
Equation~\eqref{eq:asym_init} is then rewritten as
\begin{equation}
    \frac{\partial S}{\partial \tilde{t}}=\varepsilon^2\frac{1}{r}\frac{\partial}{\partial r}\left(rS^m \frac{\partial S}{\partial r}\right)+(1-S)+\frac{p_f}{\Psi}
    \label{eq:asym_init2}.
\end{equation}
In our asymptotic regime of $\Psi^{-1}\ll 1$, it follows that $1-S\gg p_f/\Psi$ is satisfied. The leading order term, $\partial S/\partial \tilde{t}=1-S+O(\Psi^{-1})$, therefore yields
\begin{equation}
    S=1-e^{-\tilde{t}}+O(\Psi^{-1}),
\end{equation}
where we take $S(t=0)=0$.

Equation~\eqref{eq:asym_droplet} indicates that the droplet maintains the parabolic shape with its volume $V_d(t)=\pi A/2$.
From the water mass conservation, the decrease of the droplet volume corresponds to the increase of saturation through the droplet-paper interface, 
\begin{equation}
    \frac{dV_p}{d\tilde{t}}=2\pi\int_0^1 \varepsilon^2 jr\,dr=\frac{\pi}{G}(1-S),
\end{equation}
which leads to 
\begin{equation}
 A(t)=1-\frac{2}{G}(1-e^{-\tilde{t}}).  
\end{equation}
Thus, $G>2$ is required for the porous sheet to be saturated under the droplet.

\begin{figure*}[!t]
\begin{center}
\begin{overpic}[width=0.95\textwidth]{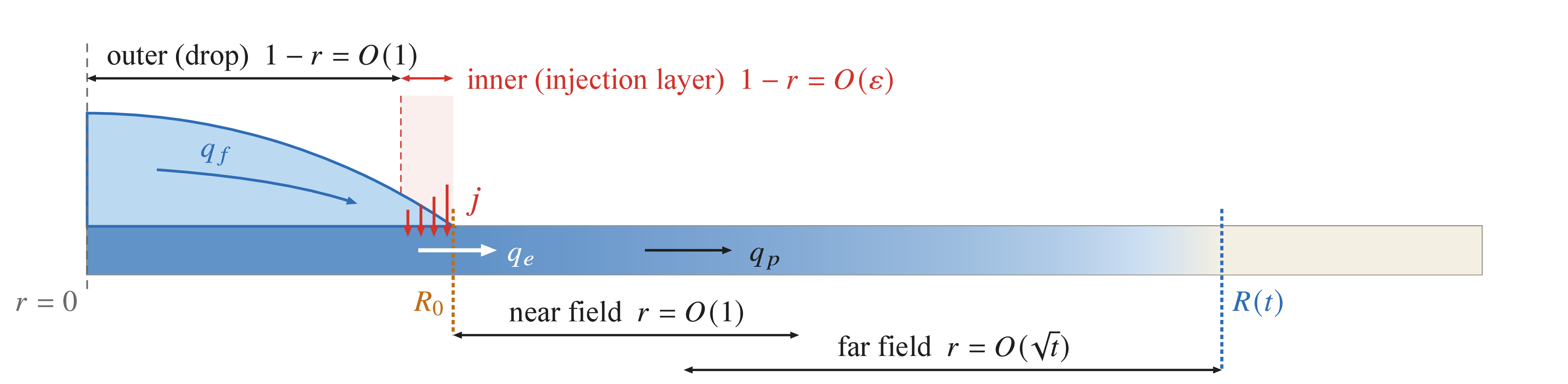}
\end{overpic}
\caption{Schematics of regions of matched asymptotic expansions. Fluid inside the contact line ($0<r<1$) contains a narrow injection region as shown in red. The inner solution ($1-r=O(\varepsilon)$) is connected to the outer region $1-r=O(1)$. The asymptotic theory predicts the injection flux $j$ and fluid flux $q_f$ in the droplet. The in-paper fluid flux at the contact line is denoted as $q_e$ as shown by the white arrow. Fluid outside the contact line ($r>1$) has in-paper fluid flux $q_p$, with the near field ($r=O(1)$) and far field, the latter of which spreads out with  $r=O(\sqrt{t})$ and approaches the similarity solution.}
\label{fig:fig_regions}
\end{center}
\end{figure*}

\subsection{Water injection through the contact line}

After the porous sheet is saturated inside the contact line, we may approximate $S=1$ and $\partial S/\partial t=0$ for $0\leq r\leq 1$ until the final stage of droplet imbibition ($O(\varepsilon^2)\ll t\lesssim 0.85 t_d$) as seen in the representative simulation [Figure~\ref{fig:fig_overview}(c)].
The Richards equation [Equation~\eqref{eq:NondimW2}] for $0\leq r\leq 1$ is then written as
\begin{equation}
    \frac{1}{\Psi}\frac{1}{r}\frac{\partial}{\partial r}\left(r\frac{\partial p_p}{\partial r} \right)+G\mathcal{K}(p_f-p_p)=0
    \label{eq:eq:nondimW2saturated},
\end{equation}
which is a dimensionless form of Equation~\eqref{eq:ell_inj}. 
Let $\ell_{\rm p}$ be the lengthscale of in-plane water transport. By investigating the balance in the equation, the order estimate provides $\Psi^{-1}\ell_{\rm p}^{-2}\sim G\mathcal{K}$. Hence, $\ell_{\rm p}\sim (\Psi G\mathcal{K})^{-1/2}=\varepsilon$. The pressure difference between the droplet and porous sheet therefore decays over a distance of $O(\varepsilon)$ from the contact line and the water inlet into the porous sheet is confined to this narrow region. In Figure~\ref{fig:fig_overview}(b), this injection region is compared with the size of $\varepsilon$ in the simulation results.

We then introduce the in-plane water flux $q_p$ in the porous sheet, given by
\begin{equation}
    q_p=-\frac{S^m}{\Psi}\frac{\partial p_p}{\partial r}=\begin{cases}
    -\cfrac{\partial \Phi}{\partial r}& {\rm (unsaturated)}\\
    -\cfrac{1}{\Psi}\cfrac{\partial p_p}{\partial r} & {\rm (fully~saturated)}
    \end{cases},
\end{equation}
where $\Phi(S)$ is the Kirchhoff flux potential, defined as
\begin{equation}
    \Phi(S)=\int_0^{S} k_r(\tilde{S})\,d\tilde{S}=\frac{S^{m+1}}{m+1}
    \label{eq:Phi}.
\end{equation}

We also introduce the edge water flux $q_e$, which is the flux at the contact line, given by $q_e=q_p|_{r=1}$ [see  Figure~\ref{fig:fig_regions}]. 
Multiplying Equation~\eqref{eq:eq:nondimW2saturated} by $r$ and integrating each term from $r=0$ to $r=1$, we have
\begin{equation}
    \frac{1}{\Psi}\left[r\frac{\partial p_p}{\partial r} \right]_{r=0}^{r=1}+G\int_0^1rj\,dr=0,
\end{equation}
where the left-hand side of this equation is equal to $-q_e(t)$.
Hence, we obtain
\begin{equation}
    q_e(t)=G\int_0^1 jr\,dr+O(\varepsilon)
    \label{eq:volume_conserv}.
\end{equation}

Under the droplet, the injection flux $j$ follows 
\begin{equation}
 j=\mathcal{K}(p_f-p_p)=\mathcal{K}(4A(t)-p_p)+O(\mathcal{T}^{-1})   
\end{equation}
from Equation~\eqref{eq:asym_droplet}. Hence $\nabla^2 j= -\mathcal{K}\nabla^2 p_p$. Plugging this into  Equation~\eqref{eq:eq:nondimW2saturated}, $\Psi^{-1}\nabla^2 p_p=-Gj$, we obtain the equation for $j$ as $\nabla^2 j=\varepsilon^{-2}j$, or explicitly,
\begin{equation}
    \frac{1}{r}\frac{\partial}{\partial r}\left( r\frac{\partial j}{\partial r}\right)=\frac{j}{\varepsilon^2}.
\end{equation}
with the boundary condition, 
\begin{equation}
    \frac{\partial j}{\partial r}\bigg|_{r=1}=-\mathcal{K}\frac{\partial p_p}{\partial r}\bigg|_{r=1}=\frac{q_e}{G\varepsilon^2}.
\end{equation}
The solution for $j(r)$ is then provided as
\begin{equation}
    j(r)=\frac{q_e}{G\varepsilon}\frac{I_0(r/\varepsilon)}{I_1(1/\varepsilon)}+O(\varepsilon),
    \label{eq:exchange_flux}
\end{equation}
where $I_\nu(z)$ is the $\nu$th-order modified Bessel function of the first kind.

\begin{figure*}[!t]
\begin{center}
\begin{overpic}[width=0.9\textwidth]{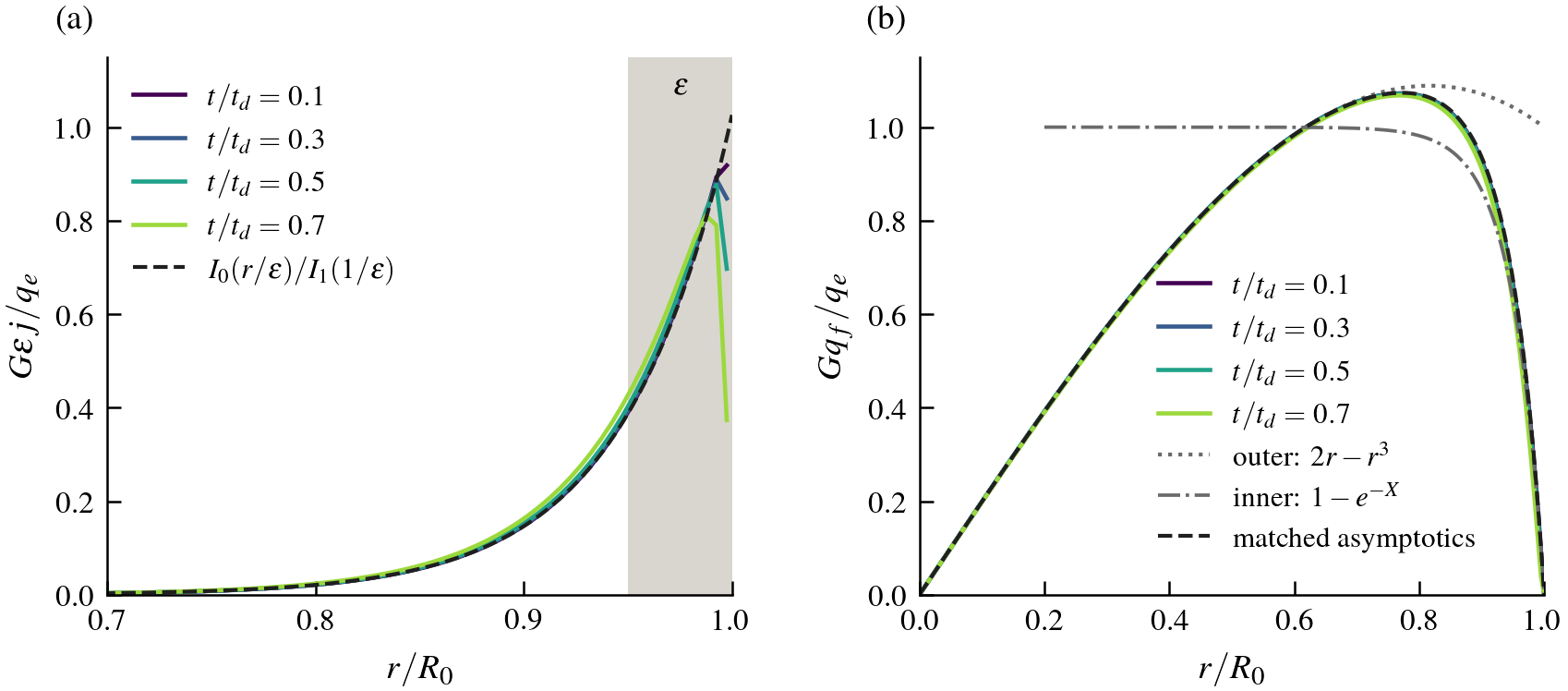}
\end{overpic}
\caption{Numerical and theoretical results of the water transport inside the droplet. (a) Time evolution of injection flux $j(r,t)$ from full numerical simulation with base parameter values (colour thick curve) and theoretical prediction in Equation~\eqref{eq:exchange_flux} (dashed line). (b) Time evolution of the water flux inside the droplet $q_f(r,t)$. The same full simulation and the matched asymptotic solution in Equation~\eqref{eq:asymp_qf} are in excellent agreement, while the inner and outer solutions fail outside the asymptotic regions.}
\label{fig:fig_asymp_droplet}
\end{center}
\end{figure*}

In Figure~\ref{fig:fig_asymp_droplet}(a), we compare the theoretical prediction in Equation~\eqref{eq:exchange_flux} with the full simulation results for the base parameter values. The asymptotic theory reproduces well the numerical results at the very end of the contact line.

In the following subsections [Sections~\ref{sec:asymp_droplet}-\ref{sec:asymp_paper}], we analyse fluid flow inside the droplet and the porous sheet.

\subsection{Flow inside a droplet}
\label{sec:asymp_droplet}

In the injection period $O(\varepsilon^2)\ll t\lesssim t_d$, the narrow injection region of $O(\varepsilon)$  produces a boundary layer in the fluid flow inside the droplet. To deal with the multiple scale problem, we introduce the inner $(1-r=O(\varepsilon))$ and outer $(1-r=O(1))$ regions and construct the fluid field via matched asymptotic expansions as schematically shown in Figure~\ref{fig:fig_regions}.

In the outer region ($r<1$), since the water injection flux is negligible, 
the thin-film equation is written, from Equation~\eqref{eq:asym_droplet}, as
\begin{equation}
 \frac{dA}{dt}(1-r^2)=-\frac{1}{r}\frac{\partial}{\partial r}\left( r q_f^{\rm out}\right),   
\end{equation}
where $q^{\rm out}_f$ is the water flux in the droplet for the outer problem. By multiplying by $r$ and integrating it from $r=0$ to $r$, we obtain
\begin{equation}
    q^{\rm out}_f=-\frac{d A}{dt}\left( \frac{r}{2}-\frac{r^3}{4}\right)+O(\varepsilon)
    \label{eq:droplet_flux_out}.
\end{equation}

To analyse the inner region with $1-r=O(\varepsilon)$, we introduce the rescaled variable,
\begin{equation}
    X=\frac{1-r}{\varepsilon} ~{\rm with }~X=O(1),
\end{equation}
which we call the inner variable.
We then expand the injection flux $j$ in Equation~\eqref{eq:exchange_flux} around $r=1$. By the asymptotic form of the modified Bessel function $I_\nu(z)$, 
\begin{equation}
    I_\nu(z)=\frac{e^z}{\sqrt{2\pi z}} \left[1-\frac{4\nu^2-1}{8z}+O(z^{-2})\right],
\end{equation}
we may rewrite $j$ with the inner variable as
\begin{equation}
    j=\frac{q_e}{G\varepsilon}g(X)~~{\rm with}~~g(X)=e^{-X}\left[1+\frac{\varepsilon}{2}(1+X)+O(\varepsilon^2) \right]
    \label{eq:g_X}.
\end{equation}
The thin-film equation then becomes
\begin{equation}
    \varepsilon\frac{\partial h}{\partial t}-\frac{1}{1-\varepsilon X}\frac{\partial}{\partial X}\left[ (1-\varepsilon X)q^{\rm in}_f\right]=-\frac{q_e}{G}g(X)
    \label{eq:thin_film_inner},
\end{equation}
where we denote the water flux in the inner region of the droplet as $q^{\rm in}_f$. Here, the first term on the left-hand side of Equation \eqref{eq:thin_film_inner} is a higher order contribution as $h=2\varepsilon AX+O(\varepsilon^2)$. Thus the equation reduces to 
\begin{equation}
    \frac{\partial q^{\rm in}_f}{\partial X}=\frac{q_e}{G}e^{-X}.
\end{equation} 
The flux in the inner region is therefore given by
\begin{equation}
    q^{\rm in}_f=\frac{q_e}{G}\left(1-e^{-X}\right)+O(\varepsilon)
    \label{eq:droplet_flux_in}.
\end{equation}

We then match the inner and outer solutions [Equations~\eqref{eq:droplet_flux_out} and \eqref{eq:droplet_flux_in}]. As $r\rightarrow 1$, these solutions have the limits, 
\begin{equation}
    q^{\rm in}_f\rightarrow \frac{q_e}{G},~~q^{\rm out}_f\rightarrow-\frac{1}{4}\frac{dA}{dt},
\end{equation}
which should be identical. Hence we have
\begin{equation}
    q^{\rm out}_f=\frac{q_e}{G}(2r-r^3)+O(\varepsilon).
\end{equation}
The matched asymptotic expression is then obtained by subtracting the common part from the sum of the two solutions as
\begin{equation}
    q_f=q^{\rm in}_f+q^{\rm out}_f-\frac{q_e}{G} 
    =\frac{q_e}{G}\left[(2r-r^3)-e^{-(1-r)/\varepsilon}\right]+O(\varepsilon)
    \label{eq:asymp_qf}.
\end{equation}

To discuss the validity of the theoretical prediction from the matched asymptotic expansion, we plot in Figure~\ref{fig:fig_asymp_droplet}(b) both the leading-order theoretical curve in Equation~\eqref{eq:asymp_qf} and full numerical results for the base parameter set. The inner and outer solutions are also shown. As seen in the figure, the matched asymptotic curve agrees with the numerical simulation, providing the uniform expression for the fluid flux inside the droplet.  These theoretical analyses therefore confirm the physical interpretation based on the scaling argument: the water outlet in the porous sheet is only possible near the contact line and the water is supplied only in the narrow injection region, which then drives the outward flow in the droplet.

\subsection{Flow inside a porous sheet}
\label{sec:asymp_paper}

We proceed to analyse the water flow inside the porous sheet. Since the porous sheet at $r>1$ is not fully saturated during the injection process, the Richards equation [Equation~\eqref{eq:NondimW2}] reads as
\begin{equation}
    \frac{\partial S}{\partial t}=\frac{1}{r}\frac{\partial }{\partial r}\left( r\frac{\partial \Phi}{\partial r}\right)
    \label{eq:Richards_unsat},
\end{equation}
with $\Phi$ being the dimensionless Kirchhoff potential introduced in Equation~\eqref{eq:Phi}.

Let us denote by $\ell_{\rm sat}$ the characteristic lengthscale of variations of $S$. The left-hand side of Equation~\eqref{eq:Richards_unsat} scales as $S/t$, whereas the right-hand side scales as $S/\ell_{\rm sat}^2$. By the balance of both sides, the scaling of $\ell_{\rm sat}$ results in $\ell_{\rm sat}\sim\sqrt{t}$, indicating that the length of the wet region $R(t)$ also scales as $R\sim \sqrt{t}$. 

We here consider two distinguished limits, the near field ($r\ll \ell_{\rm sat}$) and the far field ($r\gg \ell_{\rm sat}$). Focusing on the long-time behaviour with $1\ll t\lesssim t_d$, where the two fields are sufficiently separated, we will construct the solution of Equation~\eqref{eq:Richards_unsat} via the matched asymptotic analysis as in Section~\ref{sec:asymp_droplet} [see also Figure~\ref{fig:fig_regions}].

In the near region around the contact line, the right-hand side dominates in Equation~\eqref{eq:Richards_unsat}, which leads to the quasi-steady equation. With the boundary condition, $q_p|_{r=1}=q_e=-\partial \Phi/\partial r$ and $S(1,t)=1$, we have the near-field solution,
\begin{equation}
    \Phi^{\rm near}(S)=\Phi_1-q_e\log r+O(r^2/t)
    \label{eq:Phi_near},
\end{equation}
where $\Phi_1=\Phi(1)$. 

In the far field, the lengthscale scales as $r=O(\sqrt{t})$. Hence, we introduce a rescaled variable $\eta=r/\sqrt{t}$ and $F(\eta, t)=S(r,t)$.  Equation~\eqref{eq:Richards_unsat} is then rewritten as
\begin{equation}
    t\frac{\partial F}{\partial t}-\frac{\eta}{2}\frac{\partial F}{\partial \eta}=
    \frac{1}{\eta}\frac{\partial}{\partial \eta}\left( \eta\frac{\partial \Phi(F)}{\partial \eta}\right)
    \label{eq:Richards_scaled}.
\end{equation}
In the long-time limit, the injection at $r=1$ is rescaled as $\eta=1/\sqrt{t}\rightarrow 0$ and the far-field solution is regarded as the Richards equation with a constant injection source at the origin, which we write as $2
\pi q(t)$. Since the flow rate at the radius $r$ is given by $2\pi rq_p$,
the boundary condition for Equation~\eqref{eq:Richards_scaled} becomes
\begin{equation}
    -\eta\frac{\partial \Phi(F)}{\partial \eta}\rightarrow q(t)~(\eta\rightarrow 0).
\end{equation}
The outer boundary condition is $F=0$ at $\eta_f=R/\sqrt{t}$.

For the far-field solution, the leading-order contributions are obtained by dropping the $\partial F/\partial t$ term in Equation~\eqref{eq:Richards_scaled} \citep{quiros1999asymptotic} as
\begin{equation}
    -\frac{\eta}{2}\frac{dF}{d\eta}=\frac{1}{\eta}\frac{d}{d\eta}\left(\eta\frac{d\Phi^{\rm far}(F)}{d\eta} \right)
    \label{eq:similarity},
\end{equation}
which is known to have a similarity solution \citep{babu1980perturbation},
\begin{equation}
    \Phi^{\rm far}(F)=-q\log \eta+C(q)+O(\eta^2)
    \label{eq:Phi_F}.
\end{equation}
With the power-law constitutive relation, the similarity solution is given by
\begin{equation}
    F_\lambda(\eta)=\lambda F(\eta/\lambda^{m/2}), ~\Phi^{\rm far}(\lambda F)=\lambda^{m+1}\Phi^{\rm far}(F),
\end{equation}
with $\lambda>0$.
As a reference solution, we denote by $F_1(\eta)$ the similarity solution whose front end is located at $\eta_f=1$, so that $F_1(1)=0$.  The far-field solution is then evaluated for $F_1(\eta)$ as
\begin{equation}
    \Phi^{\rm far}(F_1(\eta))=-q_1\log\eta+C_1+O(\eta^2).
\end{equation}
Here, $q_1$ and $C_1(q)$ only
depend on the exponent $m$.
With the reference solution and  $\lambda=(q/q_1)^{1/(m+1)}$, we may rewrite the similarity solution as
\begin{align}
    F(\eta; q)&=\lambda F_1\left(\eta/\eta_f(q)\right),\label{eq:similarity_F1}\\
    \eta_f(q)&=\left(q/q_1\right)^{m/(2m+2)},
    \label{eq:similarity_eta}\\
    C(q)&=q\left[C_1/q_1+\log \eta_f(q) \right]\label{eq:similarity_C}.
\end{align}

We numerically obtain the similarity solution $F(\eta; q)$ by integrating over $\eta$ from $\eta_f=1$. The values $q_1$ and $C_1$ are also numerically calculated by taking the limit of $\eta\rightarrow 0$ as $q_1\approx0.389$ and $C_1\approx -0.0587$ for $m=3$.

Then, the far-field solution is constructed as $\Phi^{\rm far}(F(\eta; q))$, where the flow rate $q$ is determined by the connection to the near-field solution.
By matching the near- and far-field solutions, we find $q_e=q$ from the $\log r$ term. Similarly, matching the constant terms leads to $\Phi_1=q_e\log\sqrt{t}+C(q_e)$, which is written as 
\begin{equation}
    \Phi_1=q_e\left( \log R+C_1/q_1\right)
    \label{eq:phi1}
\end{equation}
from Equation~\eqref{eq:similarity_C}.

The matched asymptotic expansion then provides the uniform solution from the subtraction of the common part from the sum of the near- and far-field solutions. Noting that the common part is identical to the near-field solution, the uniform solution is equivalent to the far-field solution,
\begin{equation}
    \Phi(r,t)=\frac{F_1\big(r/R(t)\big)^{m+1}}{(m+1)^2\,\big[q_1\log R(t)+C_1\big]}
    \label{eq:asym_Phi}.
\end{equation}

\begin{figure*}[!t]
\begin{center}
\begin{overpic}[width=0.9\textwidth]{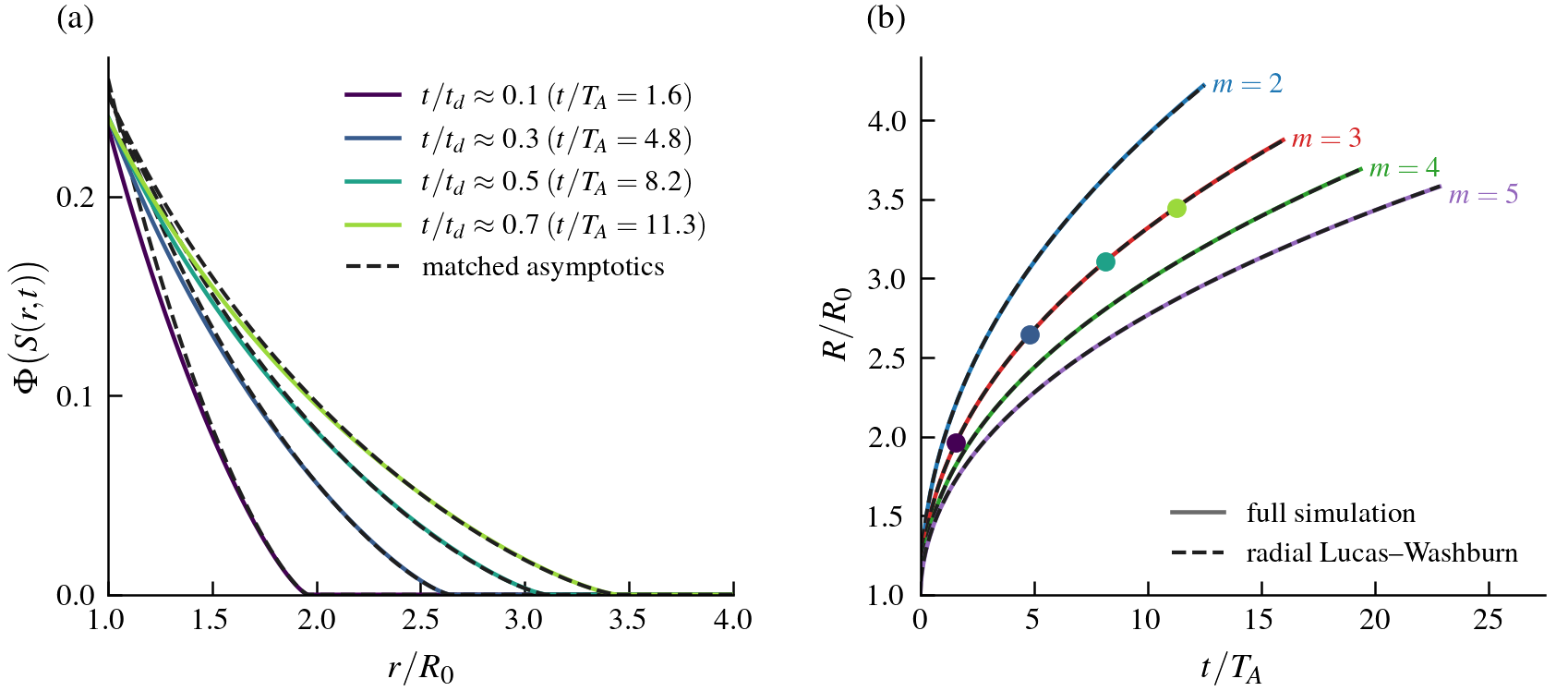}
\end{overpic}
\caption{Numerical and theoretical results in the porous sheet outside the contact line. (a) Kirchhoff potential $\Phi(S(r, t))$ from full numerical simulation with base parameter values (colour thick line) and theoretical prediction from the matched asymptotic expansion in Equation~\eqref{eq:asym_Phi} (dashed line). (b) Time evolution of the wet front with different $m$ values, with other parameters the same as the base values. Full numerical simulation results are captured by the radial Lucas-Washburn formula in Equation~\eqref{eq:LW_W}. The colour dots on the $m=3$ curve correspond to the plots in (a).}
\label{fig:fig_asymp_paper}
\end{center}
\end{figure*}

In Figure~\ref{fig:fig_asymp_paper}(a), we plot the time evolution of the Kirchhoff potential $\Phi(S(r,t))$ obtained from the full simulation with the base parameter values. We then compare the numerical results with the matched asymptotic theory in Equation~\eqref{eq:asym_Phi}, where the wet front $R(t)$ is the only input from the simulation result to calculate the theoretical curve. As seen in the figure, these are in excellent agreement, in particular at later times $t\gg 1$. 

From the theoretical analysis, we find that the water front evolves following the similarity solution and that this outward flow drives the flux $q_e$ at the contact line, which eventually gives rise to the fluid transport inside the contact line.

\subsection{Derivation of the Lucas-Washburn formula}

In the theoretical analyses above, we have considered how the water current is driven within the droplet and the porous sheet. Note here that the dynamics of the wet front $R(t)$ have been used as an input. In this subsection, we provide an asymptotic theory to describe the evolution of the wet front.

The one-dimensional imbibition process of liquids into a porous medium is a classical result, known as the Lucas-Washburn equation, and its extension to radial spreading has also been derived \citep{marmur1988radial}, which we refer to as the radial Lucas-Washburn formula in this study. Here, we provide a derivation of the radial Lucas-Washburn formula from the full model of our droplet-sheet coupled system.

In the Lucas-Washburn theory, we consider the average saturation over $1\leq r\leq R$,  
\begin{equation}
    \overline{S}:=\frac{2}{R^2-1}\int_1^R rS\,dr,
\end{equation}
which for $R\gg 1$ follows from the far-field solution,
\begin{equation}
    \overline{S}=(2/\eta_f^2)\int_0^{\eta_f} \eta F\,d\eta+O(1/R^2).
\end{equation}
Here, as the similarity solution obeys the volume conservation, we have \citep{babu1980perturbation}
\begin{equation}
    \int_0^{\eta_f}\eta F\,d\eta=q.
\end{equation}
Together with Equation~\eqref{eq:similarity_eta}, we then obtain the average saturation as
\begin{equation}
    \overline{S}=\frac{2q_e}{\eta_f^2}=2q_1(q_e/q_1)^{1/(m+1)}
    \label{eq:Sbar1}.
\end{equation}

 We then consider the volume conservation with  Equation~\eqref{eq:Richards_unsat}. By multiplying by $r$ and integrating from $r=1$ to $r=R$, we have a relation from the volume conservation,
\begin{equation}
    \frac{d}{dt}\left[ \overline{S}(R^2-1)\right]=2q_e
    \label{eq:Sbar2}.
\end{equation}

Here, the Lucas-Washburn theory assumes that the averaged saturation is time-independent, i.e. $d\overline{S}/dt=0$, which yields $\overline{S}R(dR/dt)=q_e$ from Equation~\eqref{eq:Sbar2}.
Using Equation~\eqref{eq:phi1}, we may derive the equation for $R(t)$ as
\begin{equation}
    R\frac{dR}{dt}\log\left(\frac{R}{\tilde{R}_0}\right)=D,
    \label{eq:LW_Rdot}
\end{equation}
with
\begin{equation}
    D=\frac{\Phi_1}{\overline{S}},~\tilde{R}_0=e^{-C_1/q_1}.
\end{equation}

Since  Equation~\eqref{eq:LW_Rdot} relies on the condition $t\gg 1$, we introduce an effective initial time $t_s$ and impose the boundary condition $R=\tilde{R}_0$ at $t=-t_s$. By integrating Equation~\eqref{eq:LW_Rdot} from $t=-t_s$, we finally obtain 
\begin{equation}
    \frac{R^2}{\tilde{R}_0^2}\left[2\log\left(\frac{R}{\tilde{R}_0}\right)-1 \right]+1=4\tau,
    \label{eq:LW}
\end{equation}
where $\tau=(t+t_s)D/\tilde{R}_0^2$.
Here, Equation~\eqref{eq:LW} is identical to the Lucas-Washburn formula for radial capillary transport \citep{danino1994radial, conrath2010radial}.
With the Lambert W function, the wet front evolution is explicitly written as
\begin{equation}
    R(t)=\tilde{R}_0\exp\left[\frac{1+W((4\tau-1)/e)}{2}\right]
    \label{eq:LW_W},
\end{equation}
and the edge flux $q_e$ is then given by
\begin{equation}
    q_e(t)=\frac{2}{m+1}\left[1+W\left(\frac{4\tau-1}{e}\right)\right]^{-1}.
\end{equation}

In Figure~\ref{fig:fig_asymp_paper}(b), we plot the wet front $R(t)$ from the full simulations with different $m$ values until $t=t_d$. The rest of the model parameters follow the base values.
We then use the radial Lucas-Washburn formula [Equation~\eqref{eq:LW_W}]
to fit the simulation data with three free parameters, $D$, $\tilde{R}_0$ and $t_s$.
Since the Lucas-Washburn formula is valid when $t\gg 1$ is satisfied and the porous sheet under the droplet is fully saturated, we use the simulation data in the time period of 
$0.4 \leq t \leq 0.85t_d$ for fitting. 
As seen in Figure~\ref{fig:fig_asymp_paper}(b), the radial Lucas-Washburn curve agrees excellently with the wet front evolution observed in the simulations. These agreements confirm that the imbibition dynamics in our asymptotic regime can simply be understood by radial capillary spreading under a constant source at a large time $t\gg 1$. By the fitting, we can measure the capillary diffusivity from the wet front behaviour and this method is used in estimating the model parameters from the experiment. Details will be discussed in Section~\ref{sec:expr}.

\begin{figure*}[!t]
\begin{center}
\begin{overpic}[width=0.9\textwidth]{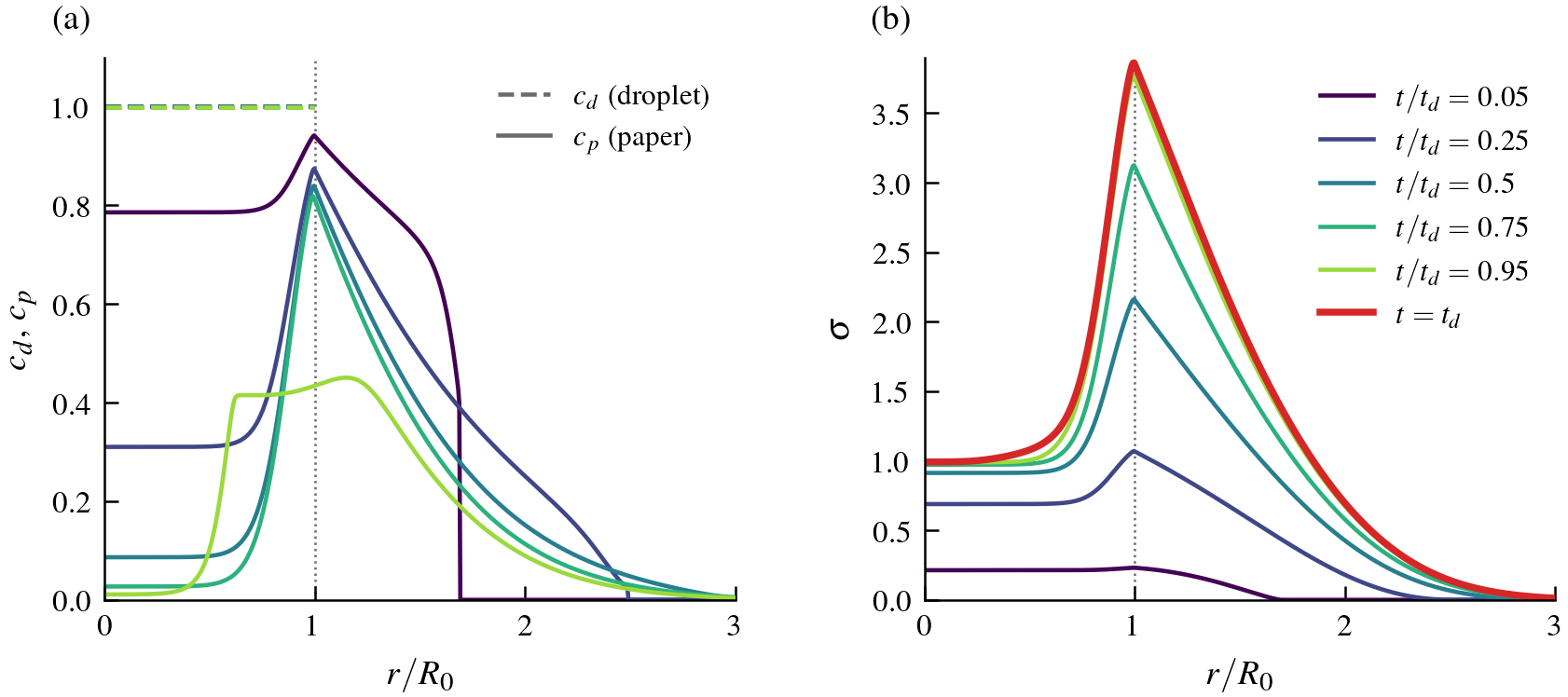}
\end{overpic}
\caption{Numerical results of particle dynamics driven by fluid flow with the base parameter set as in Figure~\ref{fig:fig_overview}. (a) Time sequences of the concentration field. The concentration inside the porous sheet decreases in time, while the concentration field inside the droplet remains constant until the droplet disappears. (b) Time sequences of the deposit field in the porous sheet, showing the peak deposit around the contact line.
}
\label{fig:fig_ink_overview}
\end{center}
\end{figure*}

\section{Particle transport in droplet imbibition into a porous sheet}
\label{sec:asymp_particle}

Following the theoretical examination of the water flow dynamics in Section~\ref{sec:asymp_water}, we proceed to consider the particle transport by the flow, developing the asymptotic theories. 

\subsection{Numerical results}

We first show the full numerical results of particle transport in Figure~\ref{fig:fig_ink_overview}. The model parameters used in the simulations are the same as the base values in Table~\ref{tab:params}. As seen in Figure~\ref{fig:fig_ink_overview}(a), the
particle concentration field in the porous sheet, $c_p(r,t)$, monotonically decreases inside the contact line ($0\leq r \leq 1$). In contrast, the concentration is kept at high values near the contact line as long as the particles are constantly injected. The injection flux $j$ becomes weaker at $t\simeq 0.85 t_d$, after which $c_p$ also decreases.

The deposit field $\sigma(r,t)$ is computed from Equation~\eqref{eq:deposit} as
\begin{equation}
    \sigma(r,t)=k_a\int_0^tc_p(r,t')\,dt'
    \label{eq:sigma}.
\end{equation}
The simulation results for the base parameter case, shown in Figure~\ref{fig:fig_ink_overview}(b), clearly show deposit accumulation near the contact line, which is therefore seen as a deposit ring. Hence, the imbibition-driven flow is sufficient to form a ring pattern. In this section, we develop the asymptotic analysis, aiming at capturing the core dynamics behind the ring formation found in the simulation.

\subsection{Particle transport and deposition under a droplet}

We start with the particle density in the droplet $c_d$.
By multiplying $c_d$ by
Equation~\eqref{eq:NondimW1} and subtracting these from Equation~\eqref{eq:NondimP1}, we obtain, after cancelling the $j$ terms, 
\begin{equation}
    h\left( \frac{\partial c_d}{\partial t}+\frac{q_f}{h}\frac{\partial c_d}{\partial r}\right)=0,
\end{equation}
which proves that $c_d$ is conserved along the fluid flow. Since the particle concentration is initially uniform within the droplet with $c_d=1$, $c_d$ is kept uniform until the droplet disappears. This is distinct from the evaporation-driven coffee ring formation, where the particles within the droplet are transported by the flow towards the contact line \citep{gelderblom2022evaporation}.

After being injected into the porous sheet, the particles are passively transported within the sheet by the outward water flows. 
By multiplying the Richards equation
[Equation~\eqref{eq:NondimW2}] by $c_p$ and subtracting these from Equation~\eqref{eq:NondimP2}, we obtain a similar conservation relation,
\begin{equation}
    S\frac{Dc_p}{Dt}=Gj(c_d-c_p)-k_ac_p
    \label{eq:Richards_particle},
\end{equation}
where we have introduced the material derivative along the fluid particle of velocity $q_p/S$ as 
\begin{equation}
    \frac{D}{Dt}=\frac{\partial }{\partial t} +\frac{q_p}{S}\frac{\partial }{\partial r}
    \label{eq:mat_der}.
\end{equation}

\begin{figure*}[!t]
\begin{center}
\begin{overpic}[width=0.9\textwidth]{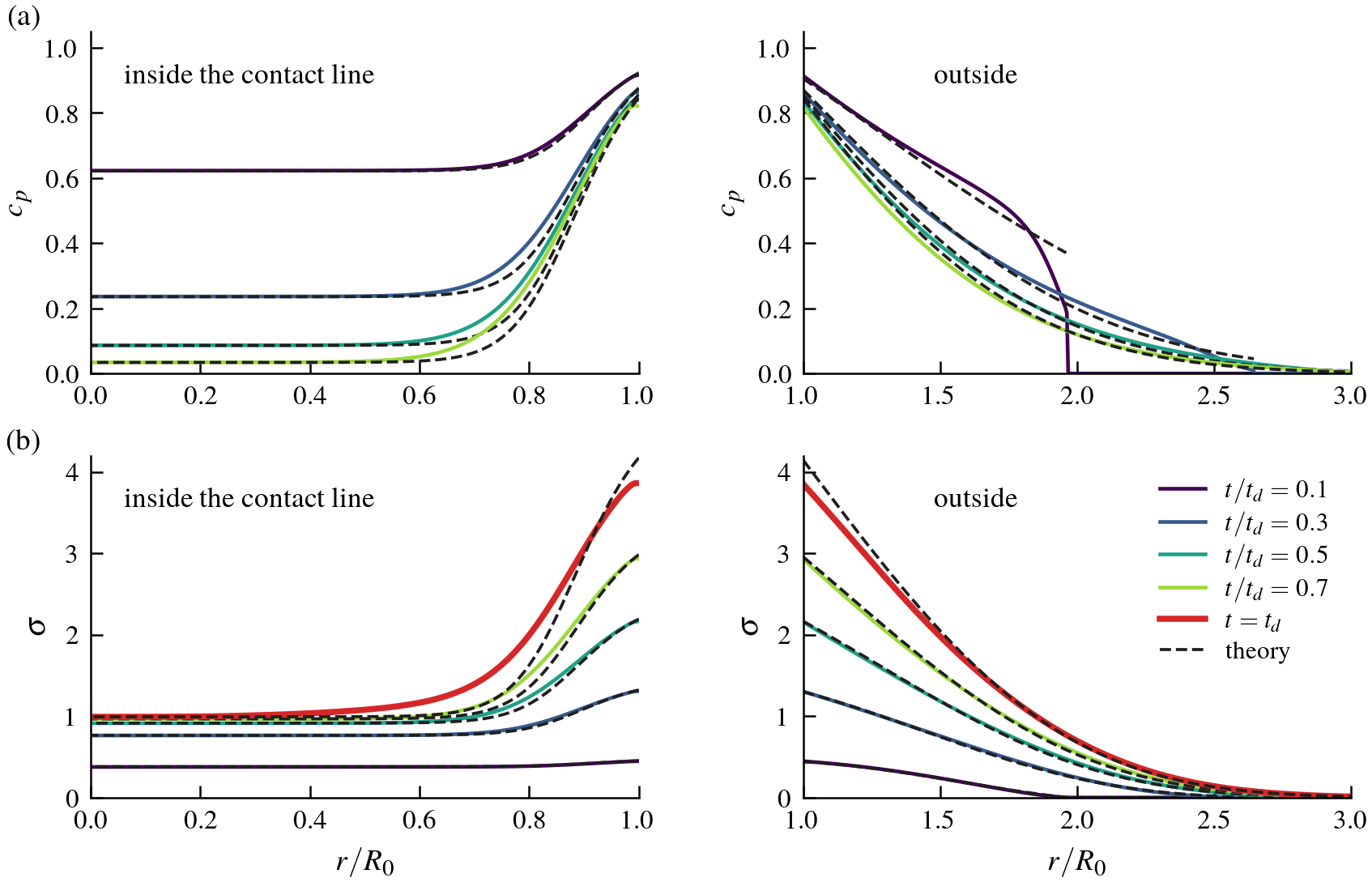}
\end{overpic}
\caption{Numerical and theoretical results of particle transport. (a) Particle concentration from full numerical simulation with the base parameter values (colour thick line) and theoretical prediction from the matched asymptotic expansion (dashed line). (b) Time evolution of the deposit field.}
\label{fig:fig_profiles}
\end{center}
\end{figure*}

After the initial supply, the porous sheet beneath the droplet becomes immediately fully saturated, which leads to the injection layer of width $O(\varepsilon)$. As in Section~\ref{sec:asymp_droplet}, we consider the inner and outer problems to construct $c_p(r,t)$ at $t\gg 1$. 

In the outer region with $1-r=O(1)$, the injection flux is exponentially small [see Figure~\ref{fig:fig_asymp_droplet}(a)] and the leading order of the outer problem in Equation~\eqref{eq:Richards_particle} is reduced to
$\partial c^{\rm out}_p/\partial t=-k_ac^{\rm out}_p$. We then obtain a uniform particle concentration,
\begin{equation}
    c^{\rm out}_p(r,t)=e^{-k_a t}+O(\varepsilon)
    \label{eq:cp_out}.
\end{equation}

For the inner problem with $1-r=O(\varepsilon)$, we use the rescaled variable $X=(1-r)/\varepsilon$, and the leading order expressions,
$q_p=q_ee^{-X}$ and $Gj=(q_e/\varepsilon)e^{-X}$ from Equation~\eqref{eq:g_X}, allow one to rewrite
Equation~\eqref{eq:Richards_particle} as
\begin{equation}
     \frac{D c^{\rm in}_p}{D t} =\frac{q_e}{\varepsilon}e^{-X}(1-c_p^{\rm in})-k_ac_p^{\rm in},
\end{equation}
which may be integrated over $t$ with $c_p(0)=1$ as
\begin{equation}
    c_p^{\rm in}(r,t)=e^{-k_at}+\int_0^t e^{-k_a(t-t')}\frac{q_e}{\varepsilon}\left(1-e^{X(t')-X(t)}\right)\,dt'
    \label{eq:cp_in_tmp1}.
\end{equation}
Here, noting that the fluid flux is $Dr/Dt=q_p$ or $DX/Dt=-(q_e/\varepsilon)e^{-X}$, we obtain along the fluid flow
\begin{equation}
    e^{X(t')}=e^{X(t)}+\frac{1}{\varepsilon}\left[ M(t')-M(t)\right],
\end{equation}
with $M(t)=\int_0^t q_e(t')\,dt'$ denoting the total water mass that moves out from $r=1$. By plugging this into Equation~\eqref{eq:cp_in_tmp1} and integrating by parts, we obtain
\begin{equation}
    c_p^{\rm in}(r,t)=1-k_a\int_0^t\frac{e^{-k_a(t-t')}}{1+e^{-X}[M(t)-M(t')]/\varepsilon}\,dt'+O(\varepsilon)
    \label{eq:cp_in}.
\end{equation}

We then connect the inner and outer solutions, Equations~\eqref{eq:cp_out} and \eqref{eq:cp_in}, via the matched asymptotic expansions. The limit of $X\rightarrow\infty$ is $e^{-k_at}$, which is the common part and is identical to the outer solution. The uniform approximation at the leading order is therefore given by
\begin{equation}
    c_p=c_p^{\rm in}+c_p^{\rm out}-e^{-k_at}=c_p^{\rm in}.
\end{equation}

The integral in Equation~\eqref{eq:cp_in} is dominated by the short time window of $\tau_X=\varepsilon e^{X}/q_e$ and we therefore assume that $q_e(t)$ is constant during this time period, which corresponds to the timescale of particle transport in the inner region, as $M(t)-M(t')\simeq q_e(t-t')$. With this approximation and the exponential integral $E_1(x)=\int_x^\infty e^{-z}/z\,dz$, Equation~\eqref{eq:cp_in} is further reduced to
\begin{equation}
    c_p(r, t)=1-{\rm Da}_Xe^{{\rm Da}_X}
    \left[ E_1({\rm Da}_X)-E_1({\rm Da}_X+k_a t)\right]
    \label{eq:cp_Da},
\end{equation}
where ${\rm Da}_X={\rm Da}\,e^X$ and ${\rm Da}=k_a\varepsilon/q_e$ is the Damk\"ohler number characterising the ratio between the timescale of particle staying in the injection layer $\varepsilon/q_e$ and the 
deposition timescale $1/k_a$. ${\rm Da}_X$ is therefore interpreted as the Damk\"ohler number at the position $X$. 

When ${\rm Da}_X\ll 1$,  ${\rm Da}\ll 1$ and $X\approx 0$ (near the contact line) hold. Then, the expression is simply $c_p\approx 1$. In the opposite limit of ${\rm Da}_X\gg 1$, which corresponds to the outer region away from the contact line, the first two terms in Equation~\eqref{eq:cp_Da} nearly cancel and we have $c_p\approx 1/{\rm Da}_X+e^{-k_a t}$. At early times with $k_at\lesssim O(1)$, $c_p\approx e^{-k_a t}$, meaning that the particles are deposited at the rate $k_a$. At later times, the contribution from $1/{\rm Da}_X$ may appear and this can be interpreted as the injection from the contact line.

\subsection{Particle transport and deposition outside the contact line}

We then discuss particle transport outside the contact line. From $SDc_p/Dt=-k_ac_p$, 
the particle concentration simply decreases by adsorption. By integrating along the fluid flow, we obtain, for $1\leq r\leq R$,
\begin{equation}
    c_p(r,t)=c_p(1,0)\exp\left[ -k_a\int_0^t \frac{dt'}{S(t')}\right]
    \label{eq:cp_near1},
\end{equation}
where $c_p(1,t)$ is
\begin{equation}
    c_p(1,t)=1-{\rm Da}\,e^{\rm Da}E_1({\rm Da})=\int_0^\infty\frac{{\rm Da}\,s\,e^{-{\rm Da}\,s}}{1+s}\,ds.
\end{equation}
Remember that the Damk\"ohler number measures how many particles are deposited while the particles travel in an injection region. Hence, when ${\rm Da}\ll 1$, the particles are rarely deposited and $c_p(0)\approx 1-{\rm Da}[\log (1/{\rm Da})-\gamma_{\rm E}]$ from the asymptotic form of the exponential integral, where $\gamma_{\rm E}\approx 0.57721$ is Euler's constant. In the opposite limit with ${\rm Da}\gg 1$, we have $c_p(0)\approx 1/{\rm Da}$, indicating that almost all the particles injected near the contact line are deposited in this region.

As the particle transport outside the contact line is mainly driven by the flow current near the contact line, we consider the same approximation of $q_e\simeq {\rm const}$ for the near-field expression, $SDr/Dt=q_p$. With Equation~\eqref{eq:Phi_near}, we have
\begin{equation}
    \int_0^t \frac{dt'}{S(t')}=\int_1^r\frac{r'dr'}{q_e}=\frac{r^2-1}{2q_e}.
\end{equation}
Hence, the particle concentration [Equation~\eqref{eq:cp_near1}] becomes
\begin{equation}
    c_p(r,t)=c_p(1,t)\exp\left[ -\frac{k_a(r^2-1)}{2q_e(t)}\right]
    \label{eq:cp_near},
\end{equation}
for $1\leq r\leq R$.

\begin{figure*}[!t]
\begin{center}
\begin{overpic}[width=0.9\textwidth]{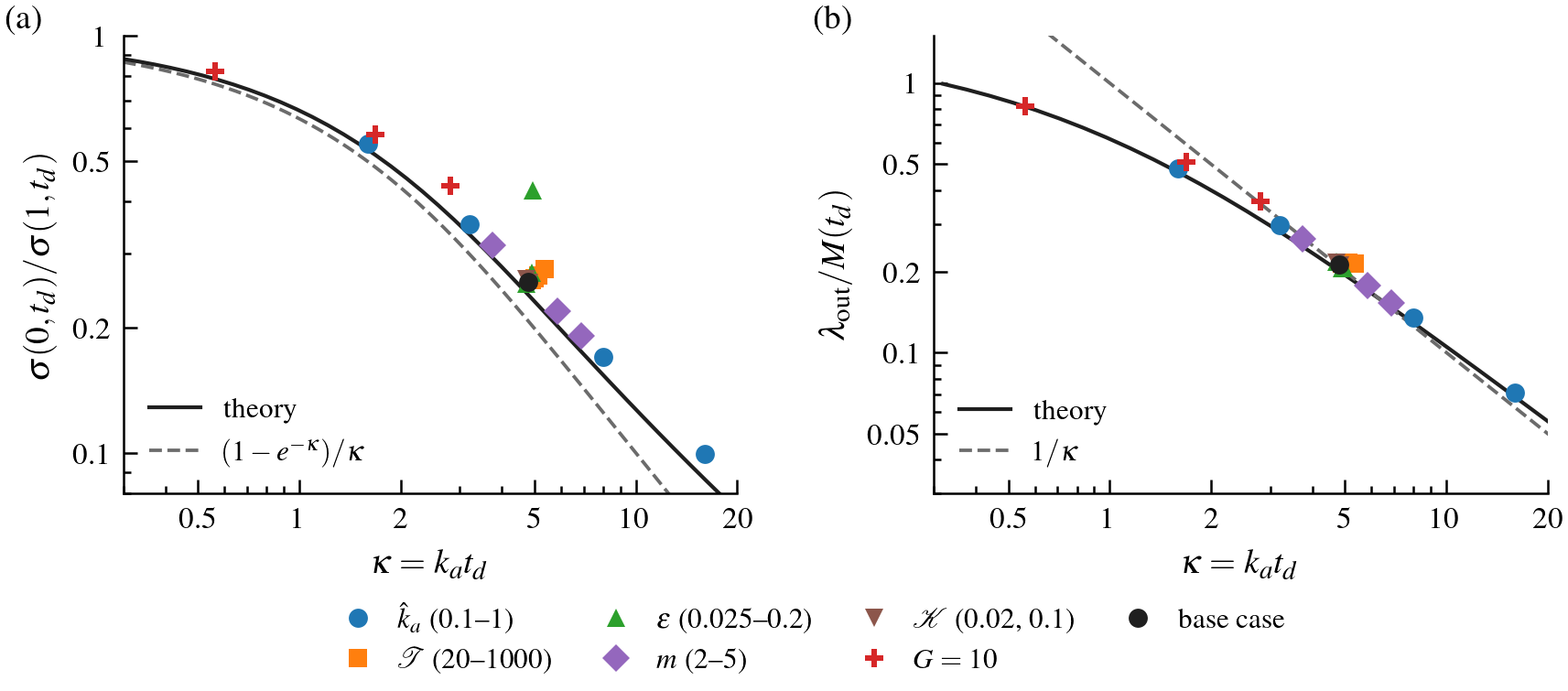}
\end{overpic}
\caption{Numerical and theoretical results of deposit ring morphology. Simulation results are plotted for 20 different parameter sets (see the main text), including the base case shown as a black circle. A theoretical prediction is made from the asymptotic expansion theory and calculated for the base case. (a) Deposit ratio between the centre of the droplet and the contact line. 
(b) Deposit spreading length outside the contact line. }
\label{fig:fig_collapse}
\end{center}
\end{figure*}

The theoretical expressions for $c_p(r, t)$ in Equations~\eqref{eq:cp_Da} and \eqref{eq:cp_near} possess a single free parameter, $q_e$, which may be estimated from Equation~\eqref{eq:phi1} as
$q_e=\Phi_1/(\log R(t)+C_1/q_1)$. If we use only the front dynamics $R(t)$ as an input from the numerical simulation, we can plot the theoretical curves for $c_p$, which are shown in Figure~\ref{fig:fig_profiles}.
The theoretical curves from the matched asymptotic theory using the small injection layer reproduce well the full simulation results, which further supports the physical picture that the particles are transported only by the injection from the layer near the contact line.

The deposit dynamics $\sigma(r,t)$ are also obtained by direct integration as in Equation~\eqref{eq:sigma} and the results are shown in Figure~\ref{fig:fig_profiles}(b), where the theoretical prediction agrees well with the full simulation results with the peak around the contact line. 
Our theoretical calculations verify that the ring deposition pattern results from the narrow injection and the outward fluid flow at the contact line.

\subsection{Deposit ring morphologies}

We proceed to analyse the morphologies of the ring pattern formed by the deposit. As an index of the ring deposit contrast, we introduce the deposit ratio between the centre of the droplet and the contact line, $\sigma(0,t_d)/\sigma(1,t_d)$. This ratio may be estimated from the matched asymptotic result [Equation~\eqref{eq:cp_Da}] as
\begin{equation}
    \frac{\sigma(0,t_d)}{\sigma(1,t_d)}
    =
    C({t_d})\left[\frac{1-e^{-\kappa}}{\kappa}\right]
    \label{eq:sigma_td},
\end{equation}
at the leading order. Here, $\kappa=k_at_d$ is the ratio of droplet persistence time to the deposition timescale, and the prefactor $C(t_d)$ is the inverse of the time-averaged $c_p(1,t)$ over the time $t_d$, given by
\begin{equation}
    \frac{1}{C(t_d)}=\frac{1}{t_d}\int_0^{t_d}c_p(1,t)\,dt,
\end{equation}
which is an $O(1)$ value.
In the limit of $\kappa\rightarrow 0$, the deposition is too slow to form a ring pattern, i.e. $\sigma(0,t_d)/\sigma(1,t_d)\rightarrow 1$.

We then plot this ratio from the full simulation results in Figure~\ref{fig:fig_collapse}(a), together with the theoretical prediction by Equation~\eqref{eq:sigma_td}. The theoretical curve shown as the thick line is calculated for the base case parameters and the corresponding full simulation result is plotted as a black circle in the figure. By setting the $O(1)$ prefactor as $C(t_d)=1$, the resulting form of the deposit ratio is simply $(1-e^{-\kappa})/\kappa$, which no longer depends on the detailed model parameters, as plotted with the dashed line. 

To further examine whether this universal property holds robustly, we performed numerical simulations with varying model parameters from the base case. The range of the parameters is: 
$\hat{k}_a=\{0.1, 0.2, 0.3, 0.5, 1\}$, $\varepsilon=\{ 0.025, 0.05, 0.1, 0.2\}$, 
$\mathcal{K}=\{0.02, 0.1\}$,
$\mathcal{T}=\{ 20, 100, 300, 1000\}$, $m=\{2,3,4,5\}$, $G=\{10, 19\}$. In total, 20 different cases have been examined.
While the case of $\varepsilon=0.2$ deviates from the theoretical curve, other simulation results follow the theoretical prediction from the matched asymptotic expansion, and the analytical expression of $(1-e^{-\kappa})/\kappa$, showing the robustness of the imbibition-driven ring formation irrespective of the details of material properties.

We then consider how the deposition spreads outside the contact line. From the asymptotic theory developed above, the deposition distribution decays exponentially according to
Equation~\eqref{eq:cp_near}.  
In Figure~\ref{fig:fig_collapse}(b), we plot the characteristic lengthscale, $\lambda_{out}$, obtained by fitting the deposit at $t=t_d$ using an exponential function.
In the figure, we show the obtained values of $\lambda_{\rm out}$ for different parameter sets as examined in Figure~\ref{fig:fig_collapse}(a), 
after being rescaled by $M(t_d)=G/4-1/2$, which is the total water volume that crosses the contact line over the time $t\in[0, t_d]$.

These numerical results are compared with the theoretical prediction from the asymptotic expansion for the base case and we confirm excellent agreement over different model parameters, which again emphasises the robustness of the transport phenomena in the asymptotic regime.

To obtain a simple explicit form, we further assume that the edge flux $q_e$ is constant over time. We then have $\overline{q}_e=M(t_d)/t_d$, and the characteristic spreading length of deposition becomes $\lambda_{\rm out}/M(t_d)=1/\kappa$, which is shown by the dashed line in  Figure~\ref{fig:fig_collapse}(b). This simple theoretical curve agrees well with the full simulation results for large $\kappa$.

\begin{figure*}[!t]
\begin{center}
\begin{overpic}[width=0.95\textwidth]{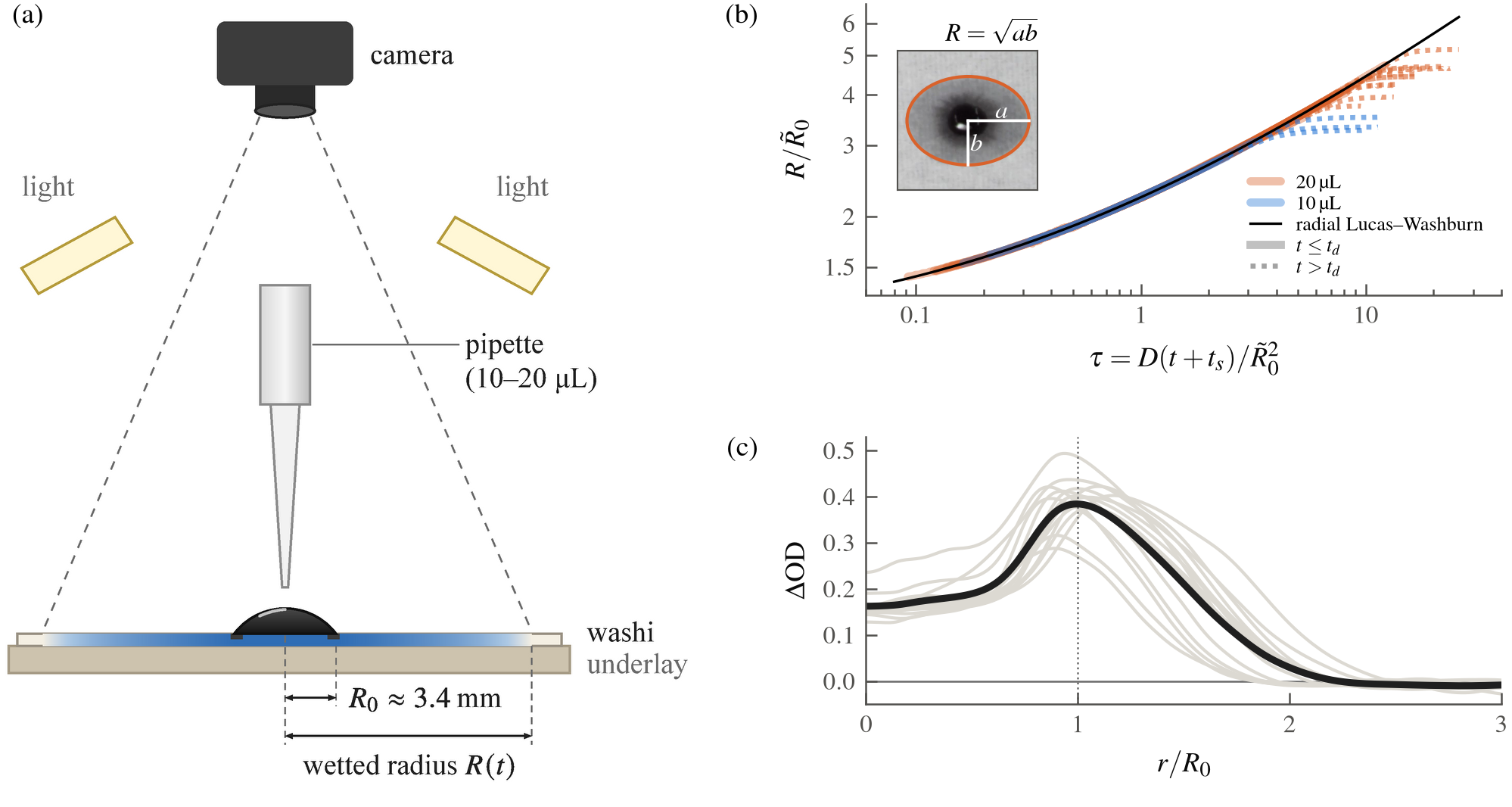}
\end{overpic}
\caption{Experimental demonstration. (a) Experimental setup. A diluted ink droplet is injected on washi paper and the imbibition behaviour is recorded by a camera from above. (b) Time evolution of the wet front in scaled time $\tau$. All the experimental runs match well with the theoretical curve from the radial Lucas-Washburn formula. Different curves correspond to different runs of experiments. (c) Shifted optical density from the images at time $t=t_d+60$~s, as an indicator of deposit fields of the ring pattern. The average values are shown by the thick black line, with individual runs shown by shaded lines.}
\label{fig:fig_expr}
\end{center}
\end{figure*}

\section{Laboratory experiments as demonstration}
\label{sec:expr}

We have so far discussed theoretical and numerical results on the imbibition-driven ring formation of colloidal suspension in the asymptotic regime, $\varepsilon, G^{-1}, \mathcal{T}^{-1}, \Psi^{-1}\ll 1$, which is widely realised in the real ink-paper system, although the model contains multiple physical parameters. These parameter values vary depending on materials and products. 
In this section, we present a laboratory experiment as a demonstration of the model studies and discuss how the model parameters were estimated from a table-top experiment. 

In our demonstration experiment, we used a commercial calligraphy ink (Sunnote, Osaka, Japan, EAN code: 4957062002007) and calligraphy washi paper (Kyowa Shiko, Ehime, Japan, EAN code: 4969757169148). After the calligraphy ink was diluted 20-fold with water, $10$-$20$~$\mu$L of the diluted ink was deposited with a micropipette onto washi paper over a fabric overlay, as schematically shown in Figure~\ref{fig:fig_expr}(a). 
We performed a total of $N=14$ runs ($V=$10~$\mu$L or $V=$20~$\mu$L) and the entire imbibition process was recorded with a digital camera (WRAYCAM-VEX120) from above. A time sequence of the recorded process is shown in Figure~\ref{fig:intro}(a).

Due to the anisotropic fibre structure of the paper, the paper permeability is also anisotropic, yielding an elliptical wetted region around the droplet. Hence, the wet front was obtained by elliptic fitting in the recorded images as shown in the inset of Figure~\ref{fig:fig_expr}(b).
We then calculated the effective radius $R(t)$ from the major and minor axes, $a$ and $b$, as $R=\sqrt{ab}$, which is then fitted by the radial Lucas-Washburn formula [Equation~\eqref{eq:LW_W}] with three free parameters $\tilde{R}_0, t_s$ and $D$. For the fitting, we used the data in 3~s$\leq t\leq 0.85t_d$. The data from the 14 runs are then rescaled and plotted in Figure~\ref{fig:fig_expr}(b), showing that all the data lie on a single master curve as expected by the asymptotic theory. 

The droplet persistence time $t_d$ is sensitive to the initial contact between the droplet and the paper. In all cases, after the droplet disappears, the spreading speed of the wet front is dramatically diminished, which may be seen as plateaus in the dotted lines in the figure.

To estimate the parameter set of the model, we use six consecutive runs of $V=$20~$\mu$L on the same paper sheet to suppress the variations, and from the asymptotic theory we obtain the estimates, $D_0 = 1.64 \pm 0.14$ mm$^2$/s, $R_0 = 3.41 \pm 0.26$ mm, where we used 
$q_1 \approx 0.389$ and $C_1 \approx -0.0587$ for $m=3$.
The parameter set in the base state is obtained from these values and summarised in Table~\ref{tab:params}.

After the droplet completely disappears, the deposit pattern becomes almost stationary. To quantify the deposit pattern, we examined the optical density, defined as ${\rm OD}=-\log_{10}B(\bm{x}, t)$, where $B(\bm{x}, t)$ is the brightness of the images at time $t=t_d+60$~s. We subtracted the optical density for the wetted region so that the shifted optical density becomes zero for the region without deposit.
In Figure~\ref{fig:fig_expr}(c), we plot the 
offset $\Delta {\rm OD}$ of all 14 runs as a function of distance from the centre of the droplet. The average value, shown by the thick black line, presents the peak deposit near the contact line, whereas the deposit in each case, shown by shaded lines, contains some variations. 

As seen in the averaged behaviour in Figure~\ref{fig:fig_expr}(c), the deposit inside the contact line is interpreted as the sum of a flat accumulation under the droplet and the strong injection near the contact line, as discussed in the previous section. 
The deposit outside the contact line, on the other hand, follows a monotonic decay, which is also expected from the theory. While the optical density qualitatively presents the deposit field, the quantitative comparison is not available. Nonetheless, this table-top experiment provides a conceptual demonstration that validates the numerical and theoretical results presented in this paper.

\section{Discussion and conclusions}
\label{sec:disc}

In this study, we have theoretically and numerically investigated the fluid dynamics of a colloidal droplet imbibing into a permeable porous sheet such as paper, motivated by recent experimental findings of an imbibition-driven deposit ring pattern, which is different from the conventional evaporation-driven coffee ring effect. 
To elucidate the fluid and particle transport, we first constructed a mathematical model, in which the droplet motion and paper saturation are mechanically coupled, by combining the thin-film theory for a droplet and the two-dimensional Richards equation for water imbibition into a porous sheet. 
We then estimated parameter ranges for the non-dimensionalised axisymmetric system, using the material data of permeable papers, showing asymptotic parameter regimes of strong imbibition, strong surface tension and a thin porous sheet, characterised by $\varepsilon, G^{-1}, \mathcal{T}^{-1}, \Psi^{-1}\ll 1$.
Most importantly, the dimensionless parameter, $\varepsilon$, represents the width of the injection layer of imbibition into a porous sheet.

By performing numerical simulations of the system, we have revealed that the outward flow current is generated inside the droplet by the strong injection in the narrow region near the contact line. The particles are then transported towards the contact line and deposited to form a ring pattern, as anticipated in previous experimental studies \citep{li2020absorption, zheng2024exploiting}.
To further understand the underlying mechanism, we focused on the asymptotic limit of a narrow injection layer ($\varepsilon\ll 1$) and performed
multiple-scale analysis both inside and outside the contact line. Inside the contact line ($0<r<1$), the narrow injection region forms a boundary layer, and the matched asymptotic analysis has successfully captured the outward flows in the droplet and the injection current. Outside of the contact line ($r>1$), water saturation spreads out with the lengthscale of $O(\sqrt{t})$, approaching the similarity solution in the far field. We have then analysed the water transport by the matched asymptotic theory that connects the wet front and flow current at the contact line, in agreement with full simulation results.
We further develop the theoretical analysis by reducing the asymptotic theory to the classical Lucas-Washburn formula for radial capillary spreading, which is useful to estimate the parameter values of the model.

The matched asymptotic expressions for the fluid transport are then used to investigate the particle transport and resulting deposition pattern. We have then analysed the deposition contrast between the centre of the droplet and the contact line after the droplet disappears. Numerical simulations with various parameter sets have confirmed that the deposition contrast, $\sigma(0, t_d)/\sigma(1, t_d)$, robustly follows a universal curve, $(1-e^{-\kappa})/\kappa$, where $\kappa=k_at_d$ quantifies the deposition during the imbibition process.
Further, by inspecting the asymptotic theory for the particle transport outside the contact line, we have derived a similar scaling curve that predicts the spreading lengthscale for the ring pattern.

Finally, we have also performed a table-top experiment using commercial calligraphy ink and paper, as a demonstration of the model and the theory. The observed wet front dynamics are captured well by the radial Lucas-Washburn formula, which we derived from the asymptotic theory and which enables one to estimate the model parameters.

Our theoretical and numerical results have relied on the parameter regimes of $\varepsilon, G^{-1}, \mathcal{T}^{-1}, \Psi^{-1}\ll 1$. Here we discuss possible dynamics outside of this regime based on numerical simulations of various parameter sets. As emphasised repeatedly, the injection layer width $\varepsilon$ is the key parameter that triggers the outward flow inside a droplet. By varying the value of $\varepsilon$ from the base parameter set, we have numerically observed that the ring pattern contrast was lost around $\varepsilon\gtrsim 0.5$, because the injection becomes spatially more uniform.

The asymptotic theory at the initial water supply revealed that $G>2$ is a necessary condition. As the dimensionless parameter $G$ represents the drop-to-paper capacity ratio, a smaller droplet possesses smaller values of $G$. According to numerical simulations, the ring pattern was weak or absent when $G\lesssim 5$, which is also compatible with the asymptotic theory. The parameter $\Psi$ also decreases for a smaller size of a droplet, but is sufficiently large for a permeable paper sheet as shown in Table~\ref{tab:params}. However, for less permeable papers such as coated inkjet papers, the asymptotic condition of $\Psi^{-1}\ll 1$ no longer holds, where both the imbibition and evaporation should contribute to the fluid flow inside the droplet \citep{hartmann2025gradient, craig2026simultaneous}. 

The strength of the droplet surface tension is characterised by $\mathcal{T}$. Our asymptotic analyses have relied on the strong surface tension so that the droplet surface shape is sustained over time. When $\mathcal{T}$ decreases, however, the droplet surface is also sucked by the injection current near the contact line, yielding a touchdown of the droplet surface around $r\approx 1$. The injection then occurs in the region away from the contact line even when $\varepsilon\ll 1$. Nonetheless, we have found by numerical simulations a deposition ring pattern even for $\mathcal{T}=0.2$, while the resulting deposition pattern shrinks so that the peak of the deposition is shifted towards the centre of the droplet as $r_{\rm peak}\approx0.78$. 

In this study, we have not included evaporation processes in the model, because the timescale of imbibition-driven ring formation is much faster than that of water evaporation. This assumption is also consistent with our results on the experimental demonstration, where the Lucas-Washburn formula without evaporation fits the observed data well. However, the evaporation becomes dominant on longer timescales, in particular after the droplet disappears.
Another limitation of the current model is the assumption of the fixed contact line, which is well supported for permeable porous media such as uncoated papers, because the droplet is easily pinned by surface roughness. When the surface cannot pin the contact line, however, the model should consider a moving contact line \citep{pham2019imbibition, craig2026simultaneous}.

For the particle transport, the current study only considers one-way coupling between the colloidal particles and fluid. The presence of particles may affect the water dynamics, as the ink particles may block the nanoporous structure of the paper, in particular for a dense colloidal suspension \citep{cummings2026filtration}. In a dense suspension including surfactants, Marangoni effects may also alter the fluid flows \citep{gelderblom2022evaporation}, while the current study focuses on a dilute suspension.
In this study, we also assume that the colloidal particles are transported along the fluid flow, and injected into a porous sheet together with the flow current. When the particle size is too large to penetrate into the paper, however, the particles should accumulate on the porous sheet. While this accumulation may be approximated by a rapid deposition rate ($k_a\rightarrow \infty$), the particle accumulation can also modify the inner fluid flow \citep{moore2025making}. 

Despite these limitations of the model, our numerical and theoretical analysis of a colloidal droplet imbibing into a permeable sheet has shown that imbibition can drive outward flow inside the droplet and form a ring deposit pattern, distinct from evaporation-driven coffee ring effects.  
Our findings based on the asymptotic analysis have revealed the underlying key flow structures, which are robustly realised in various physical systems, including our ink-paper demonstration experiment. Our theoretical results therefore provide fluid mechanical foundations, which will be useful in understanding the droplet dynamics and in designing inkjet printing, paper-based microfluidics, and artistic crafting such as painting and calligraphy.

\section*{Acknowledgements}
K.I. acknowledges the Japan Society for the Promotion of Science (JSPS) KAKENHI (Grant No. 24K21517) and the Japan Science and Technology Agency (JST), FOREST (Grant No. JPMJFR212N) and CREST (Grant No. JPMJCR25Q1). This work was partially supported by the International Institute for Advanced
Studies (IIAS), Kizugawa-shi, Kyoto, Japan.
Claude Fable 5 and Opus 5.5 were used to assist with symbolic calculations, numerical code development, and preparation of figures. The author formulated the mathematical problems, selected the computational methods and directed the use of the AI tools. The author carefully reviewed the contents and takes full responsibility for the manuscript.

\appendix

\section{Derivations of thickness-averaged Richards equations}
\label{app:depth_ave}

In this appendix, for completeness, we provide a derivation of the two-dimensional Richards equation for a thin porous sheet and the form of the injection current used in the main text.
We model a paper sheet as a porous medium with uniform thickness $h_p$. Let the upper surface of the sheet be located at $z=0$ and the bottom surface be at $z=-h_p$. The water dynamics in a porous medium may be written as the Richards equation for the saturation field $s(\bm{r}, z, t)$ and pressure field $p(\bm{r}, z, t)$ in the porous medium \citep{assouline2013infiltration}, 
\begin{equation}
    \phi \frac{\partial s}{\partial t}=\nabla\cdot\left( \frac{K_\|}{\mu}k_r(s)\nabla p\right)+\frac{\partial}{\partial z}\left( \frac{K_\perp}{\mu} k_r(s)\frac{\partial p}{\partial z}\right),
    \label{eq:3d_Richards}
\end{equation}
where $\phi$ is the effective porosity, $K_\|$ and $K_\perp$ are the permeabilities in the horizontal and perpendicular directions, and $k_r(s)$ is the relative permeability. 

In this study, we employ a simple power-law model as a closure,
$k_r(s)=s^m$, with $m>0$ being a model parameter.
To describe both saturated and unsaturated regions, we adopt a simplified piecewise-linear pressure–saturation relation, similar to that employed in \citet{jiao2009airflow},
\begin{equation}
 s(p)=
 \begin{cases}
  0, & p\leq -P_\psi ~{\rm (dry)},\\
  1+p/P_\psi, & -P_\psi<p<0~{\rm (unsaturated)},\\
  1, & p\geq 0 ~{\rm (fully~saturated)},
 \end{cases}
 \label{eq:pressure_saturation_3d}
\end{equation}
where $P_\psi>0$ is a characteristic capillary pressure. With this representation, the saturation remains at $s=1$ in fully saturated regions, while the liquid pressure can still vary \citep{egorov2003stability}.

Since the paper thickness is smaller than the horizontal lengthscales such as the droplet radius, it is useful to  consider a thickness-averaged Richards equation. We assume that the pressure at the upper surface $(z=0)$ is
\begin{equation}
    \begin{cases}
        p=p_f & |\bm{r}|<R_0 \\
        \cfrac{\partial p}{\partial z}=0 & |\bm{r}|\geq R_0
    \end{cases},
\end{equation}
since the paper is saturated under a droplet and the no-flux condition is satisfied outside the droplet region. At the bottom surface of the paper ($z=-h_p$), we impose the no-penetration condition,
\begin{equation}
    \frac{\partial p}{\partial z}=0.
\end{equation}

Denoting the thickness-averaging by the bracket 
$\langle \bullet \rangle_z:=(1/h_p)\int_{-h_p}^0 \bullet\,dz$, we obtain the thickness-averaged Richards equation for thickness-averaged saturation $S=\langle s\rangle_z$ and thickness-averaged in-paper pressure  $p_p=\langle p \rangle_z$, 
from Equation~\eqref{eq:3d_Richards}, as
\begin{equation}
    \phi h_p \frac{\partial S}{\partial t}=\nabla\cdot\left(\frac{h_pK_\|}{\mu}\langle k_r\nabla p \rangle_z \right)+ j
    \label{eq:2d_Richards},
\end{equation}
where $j$ is the water flux into the paper and is given by 
\begin{equation}
    j=\frac{K_\perp}{\mu}k_r\frac{\partial p}{\partial z}\bigg|_{z=0}
\end{equation}

Under the droplet, the paper is rapidly saturated $(s=1, k_r=1)$ and the three-dimensional Richards equation [Equation~\eqref{eq:3d_Richards}] reads
\begin{equation}
    \frac{\partial^2p}{\partial z^2}+\left(\frac{K_\|}{K_\perp}\right)\nabla^2 p =0
    \label{eq:3d_Richards_perp},
\end{equation}
with $p=p_f$ at $z=0$ and $\partial p/\partial z=0$ at $z=-h_p$. Equation~\eqref{eq:3d_Richards_perp} is solved by a Fourier expansion as
\begin{equation}
    p=p_f(\bm{r})+\sum_{n=1}^\infty a_n(\bm{r})\sin\frac{k_nz}{h_p},
\end{equation}
and
\begin{equation}
    L^2\nabla^2a_n-k_n^2 a_n=\frac{2}{k_n}L^2\nabla^2 p_f,
\end{equation}
where we then introduce an effective vertical length, $L=h_p\sqrt{K_\|/K_\perp}$ and $k_n=(2n-1)\pi/2$ ($n=1,2,\dots$).
With $\langle \sin(k_nz /h_p)\rangle_z=-1/k_n$, we have
\begin{equation}
    p_p=\langle p\rangle_z=p_f-\sum_{n=1}^\infty\frac{a_n}{k_n}
    \label{eq:an_mode_pf},
\end{equation}
which yields
\begin{equation}
    j=\frac{K_\perp}{\mu}\frac{\partial p}{\partial z}\bigg|_{z=0}=\frac{K_\perp}{\mu h_p}\sum_{n=1}^\infty k_na_n
    \label{eq:an_mode_j}.
\end{equation}

The vertical structure then decays as $a_n\propto e^{-k_n|\bm{r}|/L}$. If the paper is sufficiently thin $L\ll R_0$, only the $a_1$ mode remains. By eliminating $a_1$ from Equations~\eqref{eq:an_mode_pf}-\eqref{eq:an_mode_j}, we obtain the water flux in the form,
\begin{equation}
    j=\Lambda(p_f-p_p)
~{\rm with}~~
    \Lambda=\frac{\pi^2}{4}\frac{K_\perp}{\mu h_p}
    \label{eq:current},
\end{equation}
which is the injection current used in the main text [Equation~\eqref{eq:droplet_paper_coupling}].

Outside the droplet region $(|\bm{r}|>R_0)$, we have $k_r=s^m$. We introduce the Kirchhoff transform,
\begin{equation}
    \Phi(p)=\frac{1}{P_\psi}\int_{-P_\psi}^pk_r(\tilde{p})\,d\tilde{p},
\end{equation}
and the variable $\Phi$ is often called the Kirchhoff potential \citep{van2004steady}. With $\langle k_r\nabla p\rangle_z=\nabla \langle \Phi\rangle_z$, the thickness-averaged Richards equation [Equation~\eqref{eq:2d_Richards}] becomes  
\begin{equation}
    \phi\frac{\partial S}{\partial t}=\frac{K_\|}{\mu}\nabla^2\langle \Phi \rangle_z.
\end{equation}
To examine the vertical structure of $\Phi$, we rewrite the Richards equation [Equation~\eqref{eq:3d_Richards}] in terms of $\Phi$ as 
\begin{equation}
    \phi\frac{\partial s}{\partial t}=\frac{K_\|}{\mu}\nabla^2\Phi+\frac{K_\perp}{\mu}\frac{\partial^2 \Phi}{\partial z^2},
\end{equation}
with the boundary conditions
\begin{equation}
    \frac{\partial \Phi}{\partial z}\bigg|_{z=0}=\frac{\partial \Phi}{\partial z}\bigg|_{z=-h_p}=0.
\end{equation}
By solving these equations, we obtain the vertical structure as
\begin{equation}
    \Phi=\sum_{n=0}^{\infty} b_n(\bm{r},t)\cos\frac{n\pi z}{h_p}.
\end{equation}
As in the saturated case, for a sufficiently thin paper, we take only the lowest mode, yielding $u=\langle u\rangle_z$. Hence, $\langle u\rangle_z=u(\langle p\rangle_z)$ and we obtain
\begin{equation}
    \nabla\langle \Phi\rangle_z=k_r(S)\nabla\langle p\rangle_z,~~S=s(\langle p\rangle_z),
\end{equation}
which leads to the thickness-averaged Richards equation in Equation~\eqref{eq:Richards}.

\begin{figure*}[!t]
\begin{center}
\begin{overpic}[width=0.95\textwidth]{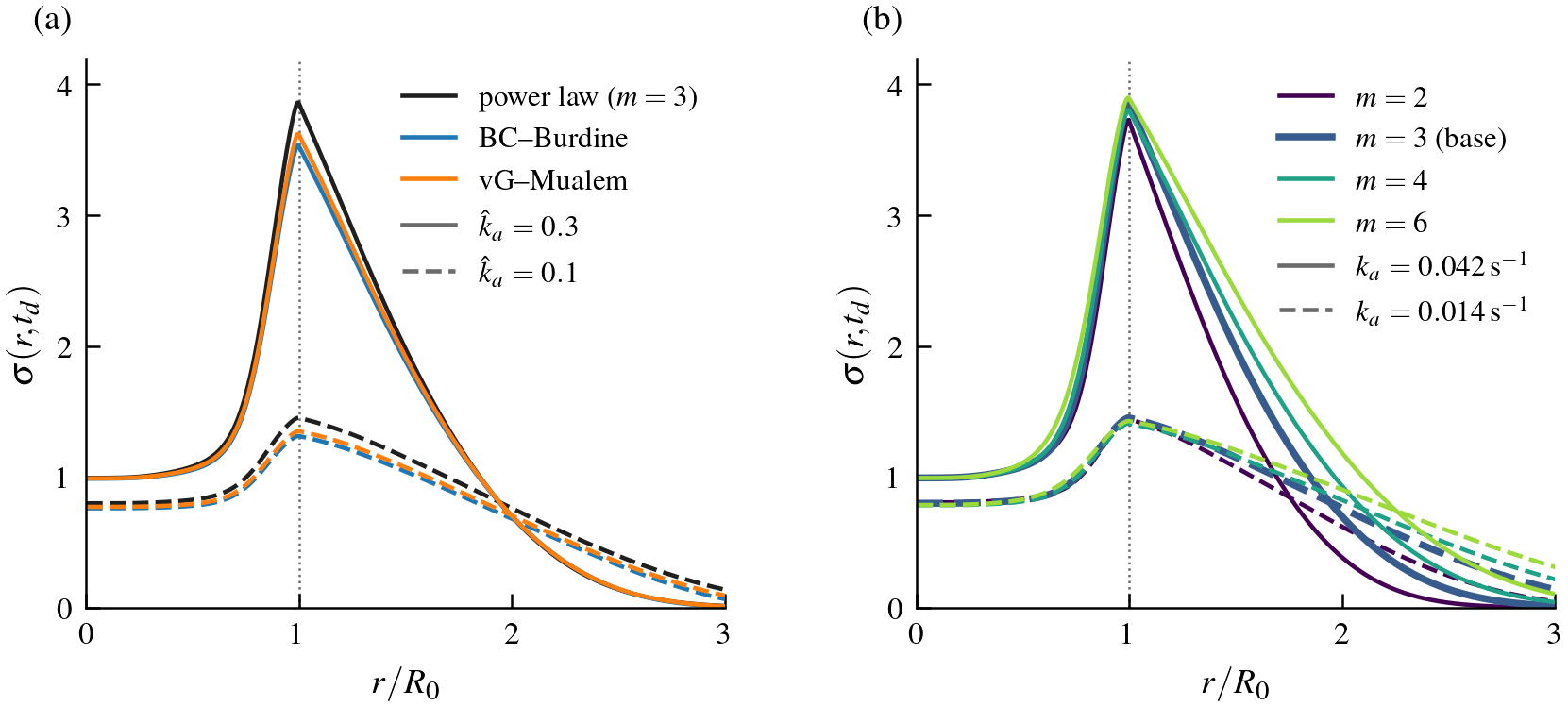}
\end{overpic}
\caption{Deposit distribution in different closure models for the Richards equation. (a) Results of different models corresponding to the $m=3$ case. (b) Results of different choices of $m$ in the power-law model.}
\label{fig:fig_models}
\end{center}
\end{figure*}

\section{Variations between more practical closure models in the Richards equation}
\label{app:richards}

In this appendix, we review various closure models in the Richards equation and provide comparisons of the numerical results among the models. In the main text, we have employed the simple power law, with the relative permeability, $k_r(S)=S^m$, and $S=1+p_p/P_\psi$ ($-P_\psi<p<0$), which yields the Richards equation for the unsaturated region, in the form of a porous medium equation, as $\partial S/\partial t=\nabla\cdot(D(S)\nabla S)$ with $D=D_0 S^m$ [Equation~\eqref{eq:Richards_PME}].

As a practical model, we consider the Brooks-Corey-Burdine model \citep{perez2017two, mehta2025based}, which employs Burdine's relation,
\begin{equation}
    k_r=S^{3+2/\lambda_{BC}}
\end{equation}
and the Brooks-Corey closure equation,
\begin{equation}
    S(p)=\left(\frac{|p_p|}{P_b} \right)^{-\lambda_{\rm BC}}~{\rm for}~p_p<-P_b,
\end{equation}
and $S=1$ for $p_p>-P_b$, 
where $\lambda_{\rm BC}$ and $P_b$ are the model parameters.
Analysing the small $S$ limit at the wet front, we have $m=2+1/\lambda_{\rm BC}$ and thus $\lambda_{\rm BC}=1$ for $m=3$. 
We then consider the Kirchhoff potential at saturation, $\Phi_1=\Phi(1)$, which is calculated for the Brooks-Corey-Burdine (BC-Burdine) model as
\begin{equation}
    \Phi_1=\frac{1}{P_\psi}\int_{-\infty}^0k_r(S(p_p))\,dp_p=\frac{P_b}{P_\psi}\left( \frac{1}{3\lambda_{\rm BC}+1}+1\right).
\end{equation}
Hence, $P_b$ is obtained from $P_\psi$ in the power law model as $P_b=P_\psi/5$ for $m=3$.

We consider another practical model, known as the 
van Genuchten-Mualem (vG-Mualem) model \citep{aslannejad2017study, rath2018experimental, buser2017heat, gerlero2023open}, given by Mualem's relation,
\begin{equation}
    k_r=S^{\ell}\left[ 1-(1-S^{1/\nu})^\nu\right]^2,
\end{equation}
and van Genuchten's equation,
\begin{equation}
    S=\left[1+\left( \frac{|p_p|}{P_{\rm vG}}\right)^{n_{\rm vG}} \right]^{-\nu} ~{\rm for}~ p_p<0,
\end{equation}
and $S=1$ for $p_p>0$.
Here, $n_{\rm vG}$ and $P_{\rm vG}$ are the model parameters, and $\nu=1-1/n_{\rm vG}$. 
We then expand the closure equations for small $S$ to approximate these relations near the wet front $(S\ll 1)$. The resulting asymptotic form is $D\sim S^{1/2+1/\nu}$ and the exponent of the power law may be related as
$m=\ell+n_{\rm vG}/(n_{\rm vG}-1)$. Following \citet{aslannejad2017study, buser2017heat}, we set $\ell=1/2$ and we use $n_{\rm vG}=5/3$ for $m=3$. To compare with the power law model, we calculate $\Phi_1=\Phi(1)$ as
\begin{equation}
    \Phi_1=\frac{1}{P_\psi}\int_{-\infty}^0k_r(S(p_p))\,dp_p
    =\frac{1}{P_\psi}\int_{0}^1 k_r(S)\frac{dp_p}{dS}\,dS=c_\psi(n_{\rm vG},\ell)\frac{P_{\rm vG}}{P_\psi},
\end{equation}
where the prefactor $c_\psi(n_{\rm vG},\ell)$ is numerically obtained as $c_\psi(5/3,1/2)\approx 0.293$. Hence, we have $P_{\rm vG} = P_\psi/(4c_\psi) \approx 0.852 P_\psi$ for $m=3$.

We have thus obtained the BC-Burdine and vG-Mualem models that correspond to the power-law model with $m=3$.  
In Figure~\ref{fig:fig_models}(a), we have plotted the deposit field at time $t_d$ for three different models, showing robust ring patterns, regardless of the closure model.

We then compare the robustness with respect to the choice of exponent $m$ in the power law model. The base parameter set summarised in Table~\ref{tab:params} is obtained from the fitting of the experimental demonstration with $m=3$. If we use $m=2$, $m=4$ or $m=6$, instead of $m=3$, the obtained fitted values are $(D_0, R_0)=(0.95$~mm$^2$/s, 3.6~mm), (2.4~mm$^2$/s, 3.3~mm), (3.9~mm$^2$/s, 3.2~mm), respectively. We then have dimensionless parameters of the model, $(G, \mathcal{T})=(15, 5500), (22,4400), (26,3500)$, respectively for $m=2, 4, 6$, 
while $\varepsilon=0.05$ and $\mathcal{K}=0.04$ are fixed.

We then plot the deposit at time $t_d$ in Figure~\ref{fig:fig_models}(b), where two $k_a$ values in the figure correspond to $\hat{k}_a=0.3$ and $\hat{k}_a=0.1$ in the $m=3$ case. The difference due to the choice of $m$ is visible only in the deposit spreading outside the contact line, and we confirm that the ring formation mechanisms are not sensitive to these model parameters.


\bibliographystyle{apsrev4-2}
\bibliography{library}

\end{document}